\documentclass[a4paper,11pt]{article} 

\usepackage{jheppub} 
\usepackage[T1]{fontenc} 
\usepackage{multirow} 
\usepackage{graphicx}  
\usepackage{mathtools} 
\usepackage{caption}
\usepackage{subcaption}
\usepackage{float,comment}

\usepackage[capitalise,english]{cleveref}
\usepackage[dvipsnames]{xcolor} \usepackage{amsmath} \usepackage{tensor}
\usepackage[utf8]{inputenc} \usepackage{caption} \usepackage{subcaption}
\usepackage{dsfont}
\usepackage{braket}
\usepackage{parskip}
\hypersetup{
		colorlinks = true,
		linkcolor = Mahogany,
		anchorcolor = Mahogany,
		citecolor = Mahogany,
		filecolor = Mahogany,
		urlcolor = Mahogany
	}
\renewcommand{\afterTocRuleSpace}{\clearpage}
\usepackage{tikz}
\usetikzlibrary{arrows.meta, positioning}
\usepackage{tikz-feynman}
\tikzset{graviton/.style={decorate, decoration={snake, amplitude=.4mm, segment length=1.5mm, pre length=.5mm, post length=.5mm}, double}}

\usepackage{bm}

 \newcommand{\beq}{\begin{equation}} \newcommand{\eeq}{\end{equation}}
\newcommand{\bc}{\begin{center}} \newcommand{\ec}{\end{center}}

\newcommand{\bea}{\begin{eqnarray}} \newcommand{\eea}{\end{eqnarray}}

\newcommand{\A}{\mathcal{A}} 
\newcommand{\M}{\mathcal{M}} 
\newcommand{\LL}{\mathcal{L}}

\newcommand{\dd}{\mathrm{d}}

\def\nn{\nonumber}

\renewcommand{\[}{\begin{equation}\begin{aligned}}
\renewcommand{\]}{\end{aligned}\end{equation}}
\newcommand{\Tr}[1]{\text{Tr}\left(#1\right)}

\newcommand{\bb}[1]{\mathbb{#1}}
\newcommand{\cl}[1]{\mathcal{#1}}
\usepackage[bb=boondox]{mathalfa}
\title{Witnessing entanglement with the S-Matrix}
\preprint{DESY-26-185}
\author[1]{Rafael Aoude,}
\affiliation[1]{Deutsches Elektronen-Synchrotron DESY, Notkestr. 85, 22607 Hamburg, Germany}%
\emailAdd{rafael.aoude@desy.de}

\author[2,3]{Nathan Moynihan,}
\affiliation[2]{Higgs Centre for Theoretical Physics, School of Physics and Astronomy, \\
The University of Edinburgh, EH9 3FD, Scotland}
\emailAdd{nathan.moynihan@ed.ac.uk}

\author[2]{and Michael L. Reichenberg Ashby}
\affiliation[3]{Centre for Theoretical Physics, School of Physical and Chemical Sciences, \\
Queen Mary University of London, 327 Mile End Road, London E1 4NS, UK}
\emailAdd{m.l.reichenbergashby@qmul.ac.uk}

\abstract{
We develop an in-in operator-based framework for constructing entanglement witnesses observables directly from scattering amplitudes. In particular, we derive an optimal witness for the spin entanglement of massive particles, which we show certifies the entanglement generated by an interaction directly in terms of an ordinary scattering amplitude, without requiring full state reconstruction. We use this setting for different applications from low-energy strong interactions to long-range mediated fermion scattering in QED. Finally, we study entanglement in a gravitationally mediated interaction, assessing its role as a useful probe to test the quantum-informational aspects of gravity in a weak-field setup.
}
\begin{document}

\maketitle

\newpage

\section{Introduction}
\label{sec:Introduction}

Quantum information theory is most often studied in the realm of atomic, optical or solid-state systems, where quantum states can be prepared, manipulated and measured with high precision. Recently, this programme has been extended to include particle interactions in quantum field theories and gravity, where recent investigations have focussed on entanglement \cite{Afik:2020onf,Afik:2022kwm,Afik:2022dgh,ATLAS:2023fsd,Bose:2017nin,Marletto:2017kzi,Aguilar-Saavedra:2023lwb}, magic (nonstabiliserness) \cite{White:2024nuc,Gargalionis:2025iqs,Gargalionis:2026onv,Gargalionis:2026iki},  Bell nonlocality \cite{Fabbrichesi:2021npl}, discord~\cite{Afik:2022dgh,Han:2024ugl}, and nonlocal advantage of quantum coherence~\cite{Afik:2026api}. 
Scattering amplitudes provide a natural framework for relating these quantum-information properties to the underlying dynamics \cite{Aoude:2020mlg,Gargalionis:2025iqs}, and in recent years both ATLAS and CMS have shown they can measure quantum-information observables in scattering experiments, including entanglement in top quark pairs~\cite{ATLAS:2023fsd,CMS:2024pts,CMS:2024zkc}. CMS has also observed magic in top quark pairs~\cite{CMS:2025cim}, and ATLAS has measured the entanglement of $Z$-boson pairs in Higgs decays~\cite{ATLAS:2026hye}. Recent similar studies have also been considered for the Electron-Ion Collider~\cite{Cheng:2025zaw,Fucilla:2026zhy,Xiao:2026tbs,Bloss:2026yrf,Hatta:2025obw}. Often, such collider-based measurements require the full reconstruction of the final state density matrix, so-called \textit{quantum tomography}, to determine a result, although there are notable exceptions \cite{ATLAS:2023fsd}. Here, we follow a different approach and construct an observable to indirectly detect the entanglement of the final state\,\footnote{In particular, the no-go theorem put forward in \cite{Abel:2025wwa,Bechtle:2025ugc} for Bell inequalities, does not apply to our proposal, which we discuss in \cref{sec:optimal_witness}.}.

Recent works have also explored direct relations between entanglement and symmetries. In low-energy QCD, entanglement suppression was found to be related to an emergent $SU(4)$ symmetry~\cite{Beane:2018oxh}. This has been further explored in a series of papers~\cite{Beane:2021zvo, Low:2021ufv, Liu:2022grf}, where it was also understood that the only spin $S$-matrices which map every product state to a product state (generating no entanglement) are the identity and the SWAP gate, up to an overall phase, at least in the s-wave channel studied. Further explorations also have connected symmetries and entanglement extremization~\cite{McGinnis:2025iab,Garrido:2025xpk,Cervera-Lierta:2017tdt,Kanemura:2026won,Lyu:2025lja} as well as connections between scattering and entanglement~\cite{Low:2024mrk,Low:2024hvn,Aoude:2024xpx,Zheng:2026pma,Kowalska:2024kbs,Kowalska:2025qmf,Chatterjee:2026amd}.

On the opposite side of the spectrum, modern methods of scattering amplitudes applied to gravitational waves have been found to be very successful in describing the intricate two-body dynamics in classical gravity. A very useful tool in obtaining observables from perturbative scattering amplitudes is known as the KMOC framework~\cite{Kosower:2018adc}, in which a proper choice of wavepackets together with a $\hbar$-counting and a recipe for the classical limit allows one to obtain the change in a given observable from an in-in construction. Although this framework was built for the classical limit, we will employ a similar philosophy applied to quantum observables.

A final motivation for our work is the recent studies in the literature regarding gravitationally mediated entanglement (GME). Bose et al.~\cite{Bose:2017nin} and Marletto and Vedral~\cite{Marletto:2017kzi} proposed testing the quantum nature of gravity by asking whether two masses, each in a spatial superposition, become entangled through their mutual gravitational interaction. Here, we take a different but similar-in-spirit setup where we compare the spin correlations of two spin-$1/2$ particles exchanging a graviton with those of the same particles propagating in a classical gravitational field.

These three directions -- colliders, symmetry and gravity -- call for a unified QFT-rooted framework to study entanglement and quantum information observables in a scattering setup. These ideas have been put forward in the classical scattering of compact objects using on-shell methods. The same tools and techniques can be brought back to quantum physics to study quantum observables.   We aim to fill the gap between quantum observables at colliders and well-developed modern methods for scattering amplitudes. In order to do so, we aim to have an in-in observable-based framework. The natural choice for the observable is the \textit{entanglement witness}, which is a hermitian operator $\mathbb{w}$ whose expectation value is non-negative on all separable states and negative on (some) entangled states. This quantity provides a sufficient (but not necessary) condition for entanglement~\cite{Bertlmann:2008qkk,Bertlmann:2005ywe,Bertlmann:2009nny}.
Entanglement witnesses have been recently studied in the context of scattering in QED~\cite{Araujo:2019mni,Fonseca:2021uhd,Shivashankara:2023koj,Blasone:2024dud,Blasone:2024jzv,Blasone:2025tor,Fonseca:2026nma}.

This paper is organised as follows: In~\cref{sec:QuantumWitnesses}, we review and introduce some basic aspects of quantum information, including the \textit{witness} operator and its optimal choice. In~\cref{sec:QuantumObservables}, we review some aspects of quantum field theory relevant to studying spin correlations and entanglement. In particular, we describe the necessary wavepackets. These are then used in~\cref{sec:WitnessesAmplitudes} to obtain the witness response. Using this framework, we obtain the response for several examples in~\cref{app:Applications}. In \cref{sec:ClassicalBackground}, we show that two initially uncorrelated fermions of distinct species remain separable if they couple only to a common classical gravitational background, in contrast to the case where a graviton is exchanged. Finally, we conclude in~\cref{sec:Conclusion}.

\newpage
\section{Entanglement witnesses}
\label{sec:QuantumWitnesses}

\subsection{States, separability and entanglement}
A general quantum state is described by a non-negative, unit-trace density operator $\rho$ on a Hilbert space. If such an operator is rank-1 (i.e. it can be written as an outer product of vectors $\ket \psi$ in the Hilbert space) it is called \textit{pure}. Otherwise, a general \textit{mixed} density operator can be expressed as a weighted sum of pure density operators,
\begin{equation}
 \rho^\text{mixed} = \sum_i {\sf p}_i \ket{\psi_i}\bra{\psi_i}, \quad \sum_i {\sf p}_i =1,\quad {\sf p}_i\ge0
\end{equation}
The purity of a state can be quantified by the trace of the squared density matrix, where $\text{Tr} \rho^2=1$ for pure states, and $\text{Tr} \rho^2<1$ for mixed states.

For a bipartite Hilbert space $\mathcal{H}_{\rm{a}\rm{b}}$ composed as the tensor product of two subsystems $\mathcal{H}_{\rm{a}\rm{b}} = \mathcal{H}_{\rm{a}}\otimes\mathcal{H}_{\rm{b}}$, a state is said to be \textit{separable} if it can be written as a convex combination of product states,
\begin{equation}
     \rho_{\rm{a}\rm{b}}^\text{sep} = \sum_i {\sf p}_i \,\rho_{\rm{a}}^{(i)}\otimes \rho_{\rm{b}}^{(i)}.
\end{equation}
All states containing only classical correlations are of this form. If no such product state decomposition exists, the state is called \textit{entangled}.
 
Canonical examples of entangled multipartite states include the Bell states, GHZ (Greenberger--Horne--Zeilinger) state, and the W state.

For 2-qubit systems, entanglement can be quantified in a basis-independent manner by the concurrence $C[ \rho]$, defined as~\cite{Wootters:1997id}
\begin{equation}
    C[ \rho] = \max\left(0,\lambda_1-\lambda_2-\lambda_3-\lambda_4\right),
\end{equation}
where $\lambda_i$ are the eigenvalues of the matrix $\omega=\sqrt{\sqrt{\rho}\cdot \tilde{\rho}\sqrt{\rho}}$ in a decreasing order where $\tilde{\rho} = (\sigma_y\otimes\sigma_y)\cdot\rho^* \cdot (\sigma_y\otimes\sigma_y)$. 
The concurrence lies in the range $0\le C\le 1$, with a strictly positive value indicating entanglement.

\subsection{Entanglement witnesses and initial state preparation}
An entanglement witness is a hermitian operator $\bb w$ which has a non-negative expectation value for every separable state, with a negative expectation value certifying the presence of entanglement~\cite{Terhal:2000wsl,Sun:2020zes}. In other words, for a given witness $\bb w$ we have:
\[
\Tr{\rho_{\rm sep}\,\bb w} &\geq 0 \qquad \text{for every separable state},\\
\Tr{\rho\,\bb w} &< 0 \,\Rightarrow \,\text{$\rho$ is entangled}.
\]
A witness therefore tests whether measured correlations are compatible with a separable state, and its expectation value is linear in the density matrix, meaning it can be obtained without reconstructing the full state. It is important to note that while $\Tr{\rho\,\bb w} < 0$ is a \textit{sufficient} condition for entanglement, it is not \textit{necessary}: a given witness need not detect every entangled state, and a non-negative expectation value is inconclusive, since the state could be entangled but not detected by that particular witness.

\begin{figure}[!htb]
    \centering
    \includegraphics[width=3in]{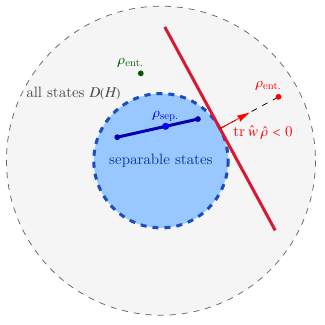}
    \caption{An \textit{optimal} witness corresponds to a hyperplane tangent to the convex set of separable states. All separable states (in blue) yield a non-negative expectation value while a negative expectation value guarantees entanglement. However a given witness is insensitive to the entanglement of some states, e.g. the green point.}
    \label{fig:placeholder}
\end{figure}

Let's consider a simple example with the maximally entangled two-qubit singlet $\ket{\Psi^-}\coloneq \frac{1}{\sqrt{2}}(\ket{01}-\ket{10})$, where $\ket{0}$ and $\ket{1}$ denote spin up and spin down along a chosen axis. We can define a canonical witness for this state \cite{horodecki_reduction_1999}
\[
\label{eq::canonical-witness-psi-minus}
\bb w_{\Psi^-}
= \frac12\bb{1}_{\rm{a}\rm{b}}-\ket{\Psi^-}\bra{\Psi^-}
= \frac14\left(\bb{1}_{\rm{a}\rm{b}}+\sum_{i=1}^{3}\sigma_i\otimes\sigma_i\right),
\]
where $\bb{1}_{\rm{a}\rm{b}}$ is the identity on the two-spin space and $\sigma_i$ are the Pauli matrices in the chosen spin basis. The squared overlap of any normalised product state with the singlet is at most $1/2$, which guarantees a non-negative witness expectation value for every separable state. For the singlet itself, we find $\braket{\Psi^-|\bb w_{\Psi^-}|\Psi^-}=-1/2$.

\begin{figure}[h]
\label{fig::witnessing-werner-state-entanglement}
    \centering
    \includegraphics[width=0.7\linewidth]{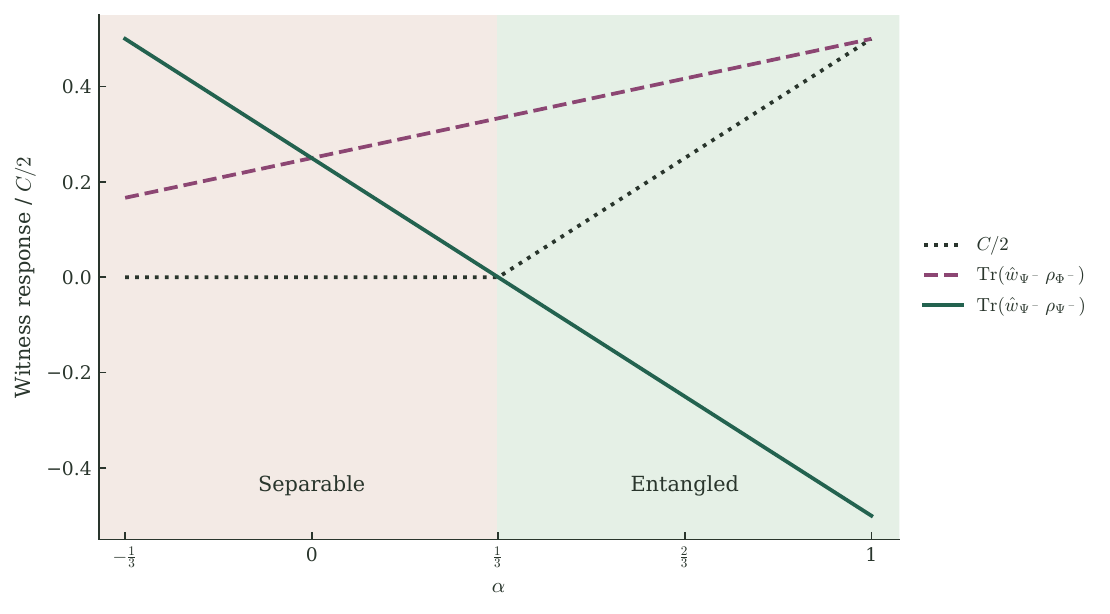}
    \caption{Expectation value of the witness operator $\bb{w}_{\Psi^-}$ on the Werner states $\rho_{\Psi^-/\Phi^-}(\alpha)$}
    \label{fig:werner-state-witness-response}
\end{figure}

Furthermore, we could consider the action of this witness on two Werner states~\cite{Werner:1989zz} constructed from different maximally entangled Bell states:
\begin{align}
    \rho_{\Psi^-}(\alpha) &= \frac{1-\alpha}{4}\mathbb{1}_{\rm{a}\rm{b}}+\alpha \ket{\Psi^-}\bra{\Psi^-},\\
    \rho_{\Phi^-}(\alpha) &= \frac{1-\alpha}{4}\mathbb{1}_{\rm{a}\rm{b}}+\alpha \ket{\Phi^-}\bra{\Phi^-}.
\end{align}
where $\ket{\Phi^-}\coloneq\frac{1}{\sqrt{2}}(\ket{00}-\ket{11})$.
This 1-parameter family of mixed states is separable for $-\frac13\le \alpha\le\frac13$ and entangled for $\frac13 < \alpha\le1$. \cref{fig:werner-state-witness-response} shows that while the witness $\mathbb{w}_{\Psi^-}$ is fully sensitive to the entanglement of $\rho_{\Psi^-}(\frac13<\alpha\le1)$, when applied to another state $\rho_{\Phi^-}$ it gives no useful information about the entanglement. However it still remains true that for all separable states of either form, the expectation value is non-negative.

\subsection{Optimal witnesses}
\label{sec:optimal_witness}
Later, we will consider scattering particle states which are pure and separable in spin, and we wish to identify a family of witness operators whose expectation values vanish on these states. To make this explicit, we take an arbitrary normalised incoming spin state $\ket{\xi}=\ket{\xi_A}\otimes\ket{\xi_B}$, with $\rho_{\rm in}=\ket{\xi}\bra{\xi}$, and choose a normalised orthogonal state $\ket{\bar\xi_a}$ for each local spin, satisfying $\braket{\bar\xi_a|\xi_a}=0$, for $a=A,B$. The product state $\ket{\bar\xi}=\ket{\bar\xi_A}\otimes\ket{\bar\xi_B}$ then has both spins flipped relative to the incoming state, and we define a family of witnesses parametrised by a relative phase $\varphi$
\[\label{eq:phase_witness}
\ket{\Phi_\varphi}
=\frac{\ket{\xi}+e^{i\varphi}\ket{\bar\xi}}{\sqrt2},
\qquad
\bb w_\varphi
=\frac12\bb 1_{\rm{a}\rm{b}}-\ket{\Phi_\varphi}\bra{\Phi_\varphi}.
\]

For $\ket\xi=\ket{\uparrow\downarrow}$ and $\ket{\bar\xi}=\ket{\downarrow\uparrow}$, the choice $\varphi=\pi$ reproduces the singlet and its witness introduced above. For a normalised product state $\ket{\alpha,\beta}$, the Cauchy--Schwarz inequality gives $|\braket{\alpha,\beta|\Phi_\varphi}|^2\leq1/2$, so, by convexity, every member of this family is non-negative on separable states. In particular,
\[
\braket{\xi|\bb w_\varphi|\xi}=0,
\qquad
\braket{\Phi_\varphi|\bb w_\varphi|\Phi_\varphi}=-\frac12.
\]

The incoming state saturates the separable bound for every phase.

Given this family, we define the \textit{optimal witness} for a particular outgoing state as the member of that family which minimises its expectation value. If we have a theoretical prediction for the outgoing state (say, from the $S$-matrix), then the witness need not be chosen independently of the dynamics, and we can instead use the predicted final state to select the phase that minimises the witness expectation value.

For an arbitrary normalised outgoing spin density matrix $\rho_{\rm out}$, which need not be pure, we find
\[
\Tr{\rho_{\rm out}\bb w_\varphi}
&=\frac12\left[
1-\bra{\xi}\rho_{\rm out}\ket{\xi}
-\bra{\bar\xi}\rho_{\rm out}\ket{\bar\xi}
\right]-\operatorname{Re}\left[
e^{-i\varphi}\bra{\bar\xi}\rho_{\rm out}\ket{\xi}
\right].
\]
The phase dependence is therefore determined entirely by the matrix element $\bra{\bar\xi}\rho_{\rm out}\ket{\xi}$, and when this is nonzero its phase fixes the optimal witness,
\[
\varphi_{\rm opt}
=\arg\left(\bra{\bar\xi}\rho_{\rm out}\ket{\xi}\right)
\quad (\mathrm{mod}\ 2\pi),
\qquad
\bb w_{\rm opt}=\bb w_{\varphi_{\rm opt}},
\]
and the corresponding minimum is
\[\label{eq:phase_optimisation}
\min_\varphi\Tr{\rho_{\rm out}\bb w_\varphi}
=\frac12\left[
1-\bra{\xi}\rho_{\rm out}\ket{\xi}
-\bra{\bar\xi}\rho_{\rm out}\ket{\bar\xi}
\right]
-\left|\bra{\bar\xi}\rho_{\rm out}\ket{\xi}\right|.
\]
If this matrix element vanishes, the expectation value is independent of $\varphi$. We see then that only the phase of a single matrix element of the predicted outgoing density matrix is needed to select the optimal witness within this family. A negative measured expectation value then certifies entanglement without requiring full state reconstruction. In particular, this is true even if our prediction for $\varphi_{\rm opt}$ is completely wrong, where at worst we will simply miss some present entanglement. Importantly, no choice of $\varphi$ can give us a false signal of entanglement by producing a negative expectation value on a separable state. We should be a little careful, however, about what we mean by a \textit{measured} expectation value. We are not taking into account experimental measurement through tomography. For example, at colliders, one typically infers spin correlations from the angular distribution of the products of a scattering, assuming the validity of quantum mechanics. As was recently pointed out in refs. \cite{Bechtle:2025ugc,Abel:2025wwa}, such a measurement is not necessarily able to test quantum mechanics against local hidden variable theories. This is a somewhat different question from the one we are interested in here, where we of course assume QFT and QM and work within their framework, where we can ask whether the observed spin correlations are compatible with \textit{any} separable quantum state (see also \cite{Aguilar-Saavedra:2026rsx}).

We can choose $\ket{\uparrow}$ and $\ket{\downarrow}$ for spin up and spin down along the $z$ axis. Two useful configurations that we will consider are the aligned state $\ket{\xi_\parallel}=\ket{\uparrow\uparrow}$ and the transverse state $\ket{\xi_\perp}=\ket{++}$, where $\ket{\pm}$ are defined as
\begin{align}
\label{eq:PMstates}
    \ket\pm \coloneq(\ket{\uparrow}\pm\ket{\downarrow})/\sqrt2,
\end{align} 
denoting spin up and spin down along the $x$ axis. At $\varphi=0$, both preparations give the same Bell target, since
\[
\frac{1}{\sqrt 2}(\ket{++}+\ket{--})=\frac{1}{\sqrt 2}(\ket{\uparrow\uparrow}+\ket{\downarrow\downarrow}),
\]
and therefore the same witness
\[\label{eq:bell_witness}
\bb w_0=\frac14\left(\bb 1_{\rm{a}\rm{b}}-\sigma_x\otimes\sigma_x
+\sigma_y\otimes\sigma_y-\sigma_z\otimes\sigma_z\right).
\]
The two witness families differ for general $\varphi$ and are optimised separately.

\section{Quantum observables from the S-matrix}
\label{sec:QuantumObservables}

\subsection{Asymptotic states and spin density matrices}
\label{sec:AsymptoticStates}
In the previous section, we considered only the spin degree of freedom of the particles, ignoring the momenta. This setup is familiar in pure quantum mechanics. However, in a generic quantum field theory (QFT) the spin is associated with, and quantised with respect to, a given momentum. Taking a single particle in QFT, we have a linear combination of momentum and spin states,
\begin{align}
    |\psi\rangle = \int_p \psi_a(p)|p,a\rangle  \quad\Rightarrow\quad \rho_{\psi} = |\psi\rangle\langle\psi| = \int_{p,\tilde{p}}\psi_a(p)|p,a\rangle \langle \tilde{p},\tilde{a}|\psi^\dagger_{\tilde{a}}(\tilde{p}),
\end{align}
where we have used the compact notation for the on-shell integral measure
\begin{align}
\label{eq:Measure_definition}
\int_p  \equiv \int \dd \Phi(p), \quad
\dd\Phi(p)=\frac{\dd^4p}{(2\pi)^3}\delta^{(+)}(p^2{-}m^2),\quad
\delta^{(+)}(p^2-m^2)\coloneqq\Theta(p^0)\delta(p^2{-}m^2).
\end{align}
The basis state $|p,a\rangle$ is an element of ${\cal H}_{\rm mom}\otimes  {\cal H}_{\rm spin} = L^2(\mathbb{R}^3)\otimes \mathbb{C}^2$ and $\psi_a(p)$ will generically contain spin-momentum correlations. However, we can prepare the state (in the initial frame) without such correlations, i.e.  $\ket{\psi} = \int_p\psi(p)\ket p \otimes \sum_a \xi_a \ket{a}$. Given a pure density matrix of this one-particle state, we can trace out the momentum sector
\begin{align}
    \text{tr}_{\rm mom}[\rho_{\psi}] \coloneq
    \int_{p'}\langle p'|\rho_{\psi}|p'\rangle = |\xi\rangle\langle \xi|
    \int_{p'}|\psi(p')|^2 = |\xi\rangle\langle \xi|
\end{align}
where we have defined $|\xi\rangle \coloneq \sum_a \xi_a|a\rangle$. (See also~\cite{Altomonte:2024upf}).

Considering now two particles in QFT, a general pure bipartite (two-particles) qubit (spin-1/2) state is given by
\begin{align}
|\textrm{in}\rangle_{\rm gen.} = \int_{p_1,p_2} \Psi_{a_1a_2}(p_1,p_2)
e^{ib\cdot p_1/\hbar}
|p_1\,p_2;a_1\,a_2\rangle
\end{align}
where again the wavefunction $\Psi_{a_1a_2}(p_1,p_2)$ generally allows for spin and/or momentum entanglement.

For our purposes we will make a similar assumption to~\cite{Kosower:2018adc} regarding the momentum separation and no initial momentum correlations. However, we will keep a more general state to account for spin entanglement, i.e. we make the replacement $\Psi_{a_1a_2}(p_1,p_2) \to \psi_{\rm a}(p_1)\psi_{\rm b}(p_2)\xi_{a_1a_2}$, and obtain the well-separated state in momentum space,
\begin{align}
\label{eq:InState_def}
 |\textrm{in}\rangle = \int_{p_1,p_2} \psi_{\rm a}(p_1)\psi_{\rm b}(p_2)\xi_{a_1a_2} e^{ib\cdot p_1/\hbar}
|p_1\,p_2;a_1\,a_2\rangle,
\end{align}
while keeping the generality in spin. 

\subsection{Inclusive observables framework}
\label{sec:InclusiveObservables}
Separable states span the full space of hermitian operators, meaning that any linear function of a state which is zero on all separable states must vanish on all states. Thus true entanglement monotones must necessarily be non-linear functions of the full state and cannot correspond to the expectation value of a physical observable. Practically determining such quantities from experiment requires reconstructing the full state via tomography over a larger sample of controlled events. The entanglement witness, as an observable, bypasses the need for full state reconstruction with the trade-off that it provides less information about the degree of entanglement of the out-state. For a fixed phase the witness expectation value is linear in the state, although its minimum over phases is in general non-linear.

Given a hermitian operator $\bb O$, the change in expectation value over a unitary evolution is given by 
\[
\Delta \bb O = \Tr{\bb O \rho_{\rm out}} - \Tr{\bb O \rho_{\rm in}}.
\]
where $\rho_{\rm{in}}$ and $\rho_{\rm{out}}$ are the corresponding density matrices, and the trace is taken over the system's Hilbert space $\cl H$. If we begin in a pure state, and evolution is governed by the $S$-matrix, then we have 
\[
\rho_{\rm{in}} = \ket{\rm in}\bra{\rm in},~~~~~\rho_{\rm{out}} = \ket{\rm{out}}\bra{\rm{out}} = S\ket{\rm{in}}\bra{\rm{in}}S^\dagger,
\]
and the change in expectation value becomes
\begin{align}
\Delta \bb{O} = \langle {\rm out} | \bb{O} | {\rm out}\rangle - \langle {\rm in} | \bb{O} | {\rm in}\rangle &= \langle {\rm in} | S^\dagger \bb{O} S| {\rm in}\rangle - \langle {\rm in} | \bb{O} | {\rm in}\rangle \nn\\
&= \underbrace{i\langle {\rm in} | (\bb{O} T - T^\dagger \bb{O})|{\rm in}\rangle}_{\Delta_1 \bb{O}} + 
\underbrace{\langle {\rm in} | T^\dagger \bb{O} T|{\rm in}\rangle}_{\Delta_2 \bb{O}}
\end{align}
where in the second line, we expanded the $S$-matrix as $S=1+iT$. The first and second terms correspond to linear-in-$T$ and quadratic-in-$T$ contributions, respectively. 

Choosing well-separated, localised scattering states, taking the classical limit and restoring an $\hbar$-counting leads to the KMOC formalism~\cite{Kosower:2018adc,Maybee:2019jus,delaCruz:2020bbn}. We are interested in genuine quantum effects; however, we will draw inspiration from the KMOC formalism in that we will consider massive particle states where some degrees of freedom are well-separated, without fully restricting ourselves to the classical domain. 

We will treat the $S$-matrix perturbatively and insert various resolutions of the identity between operators to generate explicit amplitudes. For example, expanding the relevant $T$ for a $2\to2$ scattering as $T = g^2 T_0 + g^3 T_1 +  g^4 T_2 +\cdots$. Alternatively, it would be particularly interesting to use an exponential representation of the $S$-matrix~\cite{Damgaard:2021ipf} to explore these ideas, although we shall not do so here. Adding the wavefunctions of the in-state as in~\cref{eq:InState_def} for the linear-in-$T$ at tree-level, i.e. $T_0^\dagger = T_0$,  we have
\begin{align}
\Delta_1 \bb{O} = ig^2\int\dd\mu_{\psi}(b)\;
\xi^*_{a'_1a'_2}\langle p_1'p_2';a_1'a_2'|[\bb{O},T_0]|p_1\,p_2;a_1\,a_2\rangle\xi_{a_1a_2} 
+\mathcal{O}(g^4)\notag
\end{align}
where we have defined
\begin{align}
    \dd\mu_{\psi}(b) \coloneq \dd\Phi(p_1,p_2,p_1',p_2')
    \psi^*_{\rm a}(p_1')\psi^*_{\rm b}(p_2')
    \psi_{\rm a}(p_1)\psi_{\rm b}(p_2)
    e^{-ib\cdot (p_1'-p_1)/\hbar}
\end{align}
where the next order will have contributions to both $\Delta_1^{\rm NLO}\bb{O}$ and $\Delta_2^{\rm NLO}\bb{O}$. For the linear-in-$T$ term, we have the same wavefunctions and integral, and
\begin{align}
\Delta_1^{\rm NLO} \bb{O} =
ig^4\int\!\dd\mu_{\psi}(b) 
\xi^*_{a'_1a'_2}\langle p_1'p_2';a_1'a_2'|( \bb{O}T_2-T_2^\dagger \bb{O})
|p_1\,p_2;a_1\,a_2\rangle\xi_{a_1a_2} 
+\mathcal{O}(g^{>4})\notag
\end{align}
which is given by a one-loop amplitude. The quadratic-in-$T$ term receives contribution from a two-particle cut.
\begin{align}
\Delta_2^{\rm NLO} \bb{O} =  
g^4\int\dd\mu_{\psi}(b) 
&\sum_{b_1,b_2}\int \dd\Phi(r_1,r_2)\\
&\times\xi^*_{a'_1a'_2}\langle p_1'p_2';a_1'a_2'|T_0^\dagger| r_1r_2;b_1b_2\rangle \langle  r_1r_2;b_1b_2| \bb{O} T_0|p_1\,p_2;a_1\,a_2\rangle\xi_{a_1a_2} \notag
\end{align}
plus $\mathcal{O}(g^{>4})$ contributions. Here, we have inserted a two-particle identity for the massive particles. At higher-orders, multi-particle contributions enter due to radiation effects of massless particles. Given our choice of the initial state in~\cref{eq:InState_def}, the NLO $\Delta_2\bb{O}$ term can be written as 
\begin{align}
    \Delta_2^{\rm NLO} \bb{O}  = g^4\Tr{\bb{O}T_0\ket{\rm in}\bra{\rm in}T_0}
\end{align}
Choosing the operator $\bb{O}$ to act trivially on the momentum subspace
\begin{align}
    \bb{O}=\mathbb{1}_\text{mom.}\otimes \bb{O}_\text{spin} \coloneq\left(\int_{r_1,r_2} |r_1r_2\rangle\langle  r_1r_2|\right)\otimes \bb{O}_\text{spin} 
\end{align} 
which is a frame-dependent separation. At $\mathcal{O}(T)$ we can re-express $\Delta_1 \bb{O}$ in terms of operators acting only in spin space. In this notation, $T$ becomes the amplitude in impact-parameter space smeared by the incoming wavefunctions:
\begin{align}
\label{eq:SmearedAmp}
    \Delta_1 \bb{O} &= \xi^*_{a_1'a_2'}\bra{a_1'a_2'}\left[\bb{O},i\cl{A}(b)\right]\ket{a_1a_2}\xi_{a_1a_2}\\
    \cl{A}(b)&=
    \int\dd\mu_{\psi}(b) \bra{p_1'p_2'}g^2T_0\ket{p_1p_2}
\end{align}
where $\cl{A}(b)$ is still an operator in spin space. 

In this paper, we will focus on the LO contribution $\Delta_1 \bb{O} $ and leave NLO terms for future work. 
The discussion is still restricted to pure initial states
\begin{align}
    \rho_{\rm in}^{\rm pure} = |{\rm in}\rangle \langle {\rm in}| \qquad \Rightarrow \qquad \text{tr}\left[(\rho_{\rm in}^{\rm pure})^2\right] =1,
\end{align}
which is guaranteed by the normalization of $|{\rm in}\rangle$. To further generalise, one could consider mixed states $\rho^{\rm mix.}_{\rm in} = \sum_{j} |{\rm in}_j\rangle\langle {\rm in}_j|$
where $\braket{{\rm in}_j|{\rm in}_j}$ is the probability of the $j$th component and $\sum_j\braket{{\rm in}_j|{\rm in}_j}=1$, and where $j$ represents any degree of freedom (spin, flavour, momentum, etc.) that can mix this state. In the following sections, we will choose to prepare our pure initial states but will still use the language of density matrices for convenience and compactness of the formulae. 

In quantum-information literature, one subtlety is related to how boosts change the measure of quantum entanglement or related quantities~\cite{Peres:2002wx,Peres:2003htf}. As argued in~\cite{Caban:2022uhf}, the full trace, i.e. spins+momentum, is invariant under boost
\begin{align}
    \text{Tr}[\bb{O} \rho] = \text{Tr}[\bb{O}^{\rm boosted}\rho^{\rm boosted}].
\end{align}
We will construct the building blocks to study the witness operator in QFT. We will take this operator to act non-trivially only in spin space, $\bb w = \bb 1_{\rm mom}\otimes \bb w_{\rm spin}$. Hence, the full trace is simplified to
\begin{align}
    \text{Tr}[{\bb w } \rho] = \text{tr}_{\rm spin}[\text{tr}_{\rm mom}[{\bb w } \rho]] = 
    \text{tr}_{\rm spin}[{\bb w }_{\rm spin} \text{tr}_{\rm mom}[\rho]] \eqcolon 
    \text{tr}_{\rm spin}[{\bb w }_{\rm spin} \rho_{\rm spin}]
\end{align}
where in the last equation we defined $\rho_{\rm spin}$. This makes contact with the QM discussion in~\cref{sec:QuantumWitnesses}. We note that the full trace $\text{Tr}[\bb{O} \rho]$ is invariant under boosts but not necessarily its partitions, subsystems or partial traces. For a wavepacket, the Wigner rotation of each spin depends on its momentum. The boosted witness therefore acts in general on both spin and momentum, and we cannot apply a single spin rotation after tracing out the momenta.

\subsection{Wavepackets and the infrared prescription}
\label{sec:ExactPackets}
Entanglement measures in quantum field theory are often UV or IR divergent. In scattering problems, they may suffer from additional divergences associated with the non-normalisability of plane-wave states, so that the corresponding entanglement measures are not well-defined without regularisation~\cite{Tomaras:2019sjq,Irakleous:2021ggq,Grignani:2016igg,Carney:2017jut}. To circumvent this problem, we will use sharply peaked wavepackets, following the construction of refs.~\cite{Kosower:2018adc,Karlovets:2016jrd}. We describe the incoming particles directly by $\psi_{\rm a}(p_1)$ and $\psi_{\rm b}(p_2)$, normalised with the positive-energy on-shell measure. We use the measure defined in~\cref{eq:Measure_definition}, such that  wavefunctions satisfy
$\int_{p_1}|\psi_{\rm a}(p_1)|^2=1$.

We take the packets to be peaked about the on-shell reference momenta $\bar p_{\rm a}=m_1u_{\rm a}$ and $\bar p_{\rm b}=m_2u_{\rm b}$, where $u_{\rm a,b}$ are unit four-velocities, with $\bar p_{\rm a}$ describing the momentum of the initially prepared state. The packet width $\sigma$ represents the spread of the initial state in momentum space, i.e. the standard deviation of the momentum distribution. For a wavepacket whose mean spatial momentum vanishes in the rest frame of $u_{\rm a}$, we can define it covariantly by
\[\label{eq:packet_width}
\sigma^2 = \frac13\int_{p_1}|\psi_{\rm a}(p_1)|^2
\left[(p_1\cdot u_{\rm a})^2-m_1^2\right],
\]
where the $1/3$ factor averages over the three spatial components. This reduces to the usual variance of the spatial momentum in the rest frame, where $u_{\rm a} = (1,{\bm 0})$, and the on-shell condition gives
\[
(p_1\cdot u_{\rm a})^2-m_1^2=(p_1^0)^2-m_1^2=|{\bm p}_1|^2.
\]
Using $\langle p_{1j}\rangle_{\rm a}=0$ for each spatial component (in the rest frame), we therefore find
\[
\sigma^2=\frac13\langle|{\bm p}_1|^2\rangle_{\rm a}
=\frac13\sum_{j=x,y,z}\left(\langle p_{1j}^2\rangle_{\rm a}-\langle p_{1j}\rangle_{\rm a}^2\right)
=\frac13\sum_{j=x,y,z}\operatorname{Var}_{\rm a}(p_{1j}).
\]

A useful explicit example is the wavefunction of ref.~\cite{Kosower:2018adc},
\[\label{eq:gaussian_packets}
\psi_{\rm a}(p_1)\coloneqq
\frac{2\pi\sqrt{2}}{m_1\sqrt{\xi K_1(2/\xi)}}
\exp\left[-\frac{p_1\cdot u_{\rm a}}{m_1\xi}\right],
\]
where $K_1$ is a modified Bessel function of the second kind, $\xi=(\ell_c/\ell_w)^2$, $\ell_c=\hbar/m_1$, and $\ell_w$ characterises the spatial spread of the packet. This profile is normalised with the invariant measure above. Its width is
\[
\sigma^2=\frac{m_1^2\xi}{2}\frac{K_2(2/\xi)}{K_1(2/\xi)}
=\frac{m_1^2\xi}{2}+\mathcal O(m_1^2\xi^2).
\]
We see then that, for $\xi\ll1$, the wavefunction becomes Gaussian in the rest frame of $u_{\rm a}$, with $\sigma\simeq m_1\sqrt{\xi/2}$. This relates the two width conventions for this particular profile, while the packet construction itself applies to general $\psi_{\rm a,b}$ and finite $\sigma$. Other choices, such as transverse box packets~\cite{Low:2024hvn}, can be treated with the same on-shell normalisation.

The relative displacement of the two initial particles is introduced by the phase $e^{ib\cdot p_1/\hbar}$ in the incoming state. We take $b^\mu$ to be spacelike and transverse to the reference momenta, $b\cdot\bar p_{\rm a}=b\cdot\bar p_{\rm b}=0$. Where needed, we will use an IR prescription, introducing a small parameter $\mu>0$ to regularise the divergences, and keeping it fixed in the perturbative expansion. For example, we can use $1/t\to1/(t-\mu^2)$ with $\mu>0$, and similarly for the $u$ channel.

We take the incoming spins to be uncorrelated with momentum, so that $\ket{\rm in}=\ket{\Phi_b}\otimes\ket\xi$, where $\ket{\Phi_b}$ is the normalised momentum packet specified by both $\psi_{\rm a}$, $\psi_{\rm b}$ and the impact-parameter phase. In this construction the two spin factors refer to distinguishable particles. At leading order, we can project the $T$ operator onto the incoming momentum packet, leaving an operator on the two-spin space,
\[\label{eq:spin_packet_amplitude}
\A(b)=\bra{\Phi_b}T_{\rm tree}\ket{\Phi_b}_{\rm mom}.
\]
The projection in this definition extracts the interference with the incoming packet, and the spin observable itself is inclusive: we trace over all possible outgoing momenta.

We define the tree amplitude by $\langle p_1',p_2'|T_{\rm tree}|p_1,p_2\rangle=\hat{\delta}^4(p_1+p_2-p_1'-p_2')\M(p_1',p_2';p_1,p_2)$, where $\hat{\delta}^4(k)=(2\pi)^4\delta^4(k)$ and $\M$ carries the spin indices.
Substituting into eq.~\eqref{eq:SmearedAmp} and integrating out the delta function we obtain the four-point amplitude smeared over the transfer momentum $q$ by the incoming momentum packets,
\[
\label{eq:amp_b}
{\cal A}(b)^{a_1'a_2'}{}_{a_1a_2}&= \int_{p_1,p_2}\int\!\dd\Phi_q\,\psi_{\rm a}^*(p_1+q)\psi_{\rm b}^*(p_2-q)\psi_{\rm a}(p_1)\psi_{\rm b}(p_2)\\
&\quad\times e^{-ib\cdot q/\hbar}\,\M^{a_1'a_2'}{}_{a_1a_2}(p_1,p_2;q),
\]
where $\M(p_1,p_2;q)\coloneqq\M(p_1+q,p_2-q;p_1,p_2)$.
Similar smearing of the amplitudes is used in order to put bounds on coefficients~\cite{Caron-Huot:2021rmr, Haring:2022cyf}. The transfer momentum measure is
\[
\int\dd\Phi_q \equiv \int \frac{\dd^4q}{(2\pi)^2}\,\delta(2p_1\cdot q+q^2)\,\delta(2p_2\cdot q-q^2)\Theta(p_1^0+q^0)\Theta(p_2^0-q^0).
\]
The delta functions impose the exact outgoing on-shell conditions, and the step functions select positive energies. Both kinematically allowed transfer branches are included, with their weights determined by the four packet factors. We retain the complete transfer dependence in the amplitude and in the packets.
Note here that $\psi(p_1+q) \not \approx  \psi(p_1)$, which is the typical approximation used in classical computations from scattering amplitudes~\cite{Kosower:2018adc}. The impact-parameter-smeared amplitude admits a Fano decomposition~\cite{Fano:1983zz} 
\begin{align}
\label{eq:Fano_Amp}
{\cal A}(b) = \alpha(b)\,\mathds{1}\otimes\mathds{1} + \beta_i(b)\,\sigma_i\otimes\mathds{1} + \gamma_i(b)\,\mathds{1}\otimes\sigma_i + C_{ij}(b)\,\sigma_i\otimes\sigma_j,
\end{align}
where here the Pauli matrices are defined with respect to the quantization axis of $p_i$ after performing the momentum integration. Note that the trace of this matrix is just proportional to the first coefficient, i.e $\text{tr}[{\cal A}(b)] = 4 \alpha(b)$. The relevant integrals are defined in appendix~\ref{app:ImpactIntegrals}.

Finally, with this prescription fixed, incoming--outgoing reversal of the tree amplitude gives
\[
\M(p_1',p_2';p_1,p_2)^\dagger=\M(p_1,p_2;p_1',p_2').
\]
Conjugating the packet integral and interchanging the primed and unprimed integration variables then gives $\A(b)^\dagger=\A(b)$. Its Pauli coefficients, which we use extensively below, are therefore real.

For $\A(b)=\mathcal O(e^2)$, tracing out the momenta leaves the spin state pure through order $e^2$. To see this, we note that at leading order, tracing over the momentum gives
\[
\rho_{\rm out,spin} &= \ket{\xi}\bra{\xi} + i[\cl{A}(b),\ket{\xi}\bra{\xi}] + \cl{O}(e^4)\\
&= (1+i\cl{A}(b))\ket{\xi}\bra{\xi}(1-i\cl{A}(b)) + \cl{O}(e^4)\\
&= \ket{\xi_b}\bra{\xi_b}+ \cl{O}(e^4)
\]
The reduced spin state remains pure to leading order, with its first possible loss of purity at $\cl{O}(e^4)$. Here $\ket{\xi_b}=(1+i\A(b))\ket{\xi}$.

\section{Entanglement witnesses from amplitudes}
\label{sec:WitnessesAmplitudes}

\subsection{The witness response}
\label{sec:InclusiveWitness}

The operator framework above allows us to compute spin observables directly from scattering amplitudes, and specifically we can use this to determine whether the spins are entangled as the result of some scattering experiment.
We use the spin witnesses introduced in section~\ref{sec:QuantumWitnesses} as observables on the scattering Hilbert space.

We wish to compute the change in witness expectation due to scattering, a quantity which we dub the \textbf{witness response}. For a fixed witness and an initial density operator $\rho_{\rm in}$, we define this using the construction above as
\[
\Delta w
&= \Tr{\rho_{\rm out}\bb w}-\Tr{\rho_{\rm in}\bb w}
= \Tr{\rho_{\rm in}S^\dagger[\bb w,S]}.
\]
This expression applies to both pure and mixed initial states. The trace is over the full scattering Hilbert space, or equivalently over the spin space after tracing out those unobserved degrees of freedom (e.g. the momentum). Expanding as above with $S=1+iT$, the witness response is given by
\[
\Delta w &= i\Tr{\rho_{\rm in}(\bb w T - T^\dagger\bb w)}+\Tr{\rho_{\rm in} T^\dagger\bb w T},
\]
which can be evaluated using the spin-dependent amplitudes and wavepacket construction of the preceding section.

To certify entanglement in the outgoing spin state, we require that $\braket{\bb w}_{\rm out}=\braket{\bb w}_{\rm in}+\Delta w<0$. A negative response alone is therefore not enough to certify entanglement. If the initial spin state is prepared to be separable and satisfies $\braket{\bb w}_{\rm in}=0$, however, then $\Delta w<0$ certifies that the scattering has generated spin entanglement.
\subsection{Phase-optimised witnesses from amplitudes}
\label{sec:PhaseOptimisedResponse}

We take the incoming spin state to be the pure product state $\ket\xi$ and choose $\bb w_{\rm spin}=\bb w_\varphi$ from eq.~\eqref{eq:phase_witness}. Every member of this family has zero expectation value on the incoming spin state, so a negative witness response certifies that scattering has generated spin entanglement.

We will apply the witness family of section~\ref{sec:QuantumWitnesses} to both electromagnetism and gravity, and to do so we will consider incoming momenta along $\pm\hat z$.  
For the incoming spins, we use the aligned preparation $\ket{\xi_\parallel}$ or the transverse preparation $\ket{\xi_\perp}$ introduced in section~\ref{sec:QuantumWitnesses}. At $\varphi=0$, both preparations use the common witness of eq.~\eqref{eq:bell_witness}.

In section \ref{sec:optimal_witness}, we saw that we could construct an optimal witness for a given state by picking a phase that minimises the expectation value. We can construct such a phase-optimised witness directly from the scattering amplitudes. Taking the initial state $\ket\xi$ and its doubly flipped partner $\ket{\bar\xi}$ fixed, we define
\[\label{eq:double_spin_flip}
d_\xi(b)\coloneqq\bra{\bar\xi}\A(b)\ket\xi
=\sum_{a_1',a_2',a_1,a_2}\bar\xi^*_{a_1'a_2'}\A(b)^{a_1'a_2'}{}_{a_1a_2}\xi_{a_1a_2}.
\]
Here $\xi_{a_1a_2}$ and $\bar\xi_{a_1'a_2'}$ are the coefficients of the two initial product states, for example $\{\ket{\uparrow\uparrow},\ket{\downarrow\downarrow}\}$ in the aligned case and $\{\ket{++},\ket{--}\}$ in the transverse case. These states were defined in~\cref{eq:PMstates}. Note that $d_\xi$ flips both spins and includes the wavepacket integrals and infrared prescription through $\A(b)$, e.g.  $d_\parallel=\A(b)^{\downarrow\downarrow}{}_{\uparrow\uparrow}$, while $d_\perp=\bra{--}\A(b)\ket{++}$.

Since $\A(b)$ is hermitian, which we established in section~\ref{sec:ExactPackets}, we can write the leading outgoing spin density operator as
\[
\rho_{\rm out,spin}&=\ket\xi\bra\xi+i[\A(b),\ket\xi\bra\xi]+\mathcal O(T^2),\\
\bra{\bar\xi}\rho_{\rm out,spin}\ket\xi&=i d_\xi(b)+\mathcal O(T^2).
\]
To find the optimal witness, we need to minimise the generic witness response with respect to the phase $\varphi$ as before. Since $\bb w_\varphi\ket\xi=-e^{i\varphi}\ket{\bar\xi}/2$, the witness response is
\[
\label{eq:phase-dependent-witness-response}
\Delta w_{\xi,\varphi}=i\bra\xi[\bb w_\varphi,\A(b)]\ket\xi+\mathcal O(T^2)
=\operatorname{Im}\left(e^{-i\varphi}d_\xi(b)\right)+\mathcal O(T^2).
\]
Applying the phase optimisation of section~\ref{sec:QuantumWitnesses}, we find for $d_\xi\ne0$ that
\[
\label{eq:optimised-witness-response-at-LO}
\varphi_{\rm opt}=\arg d_\xi+\frac\pi2\pmod{2\pi},\qquad
\min_\varphi\Delta w_{\xi,\varphi}=-|d_\xi|+\mathcal O(T^2).
\]
The corresponding witness operator is then given explicitly by
\[\label{eq:optimised_spin_witness}
\ket{\Phi_{\rm opt}}=\frac{\ket\xi+i\hat d_\xi\ket{\bar\xi}}{\sqrt2},\qquad
\bb w_{\rm opt}=\frac12\bb 1_{\rm{a}\rm{b}}-\ket{\Phi_{\rm opt}}\bra{\Phi_{\rm opt}},
\]
where $\hat d_\xi = \dfrac{d_\xi}{|d_\xi|}$. 
The optimal witness expectation on the incoming spin state is zero, so its outgoing expectation equals the witness response, meaning a negative result certifies generated entanglement. If $d_\xi=0$, then the optimal phase is undefined, and the witness response vanishes at leading order, giving us no information.

\subsection{Witness response versus concurrence}
\label{sec:ScatteringWitnessVersusConcurrence}
The degree of spin-spin entanglement can be quantified explicitly by the concurrence of the final reduced spin state. Writing the initial density matrix compactly as,
\begin{equation}
    \rho_\text{in} = \ket{\Phi_b,\xi}\!\bra{\Phi_b,\xi},
\end{equation}
where
\[
\ket{\Phi_b} \coloneq \int_{p_1p_2}\psi_{\rm{a}}(p_1)\psi_{\rm{b}}(p_2) e^{ib\cdot p_1/\hbar}\ket{p_1p_2},
    \,~~~~~~\ket\xi \coloneq \sum_{a_1a_2} \xi_{a_1a_2} \ket{a_1a_2}.
\]

The reduced spin density matrix for the final state, assuming an elastic interaction, is then
\begin{equation}
    \begin{aligned}
    \rho_{\text{spin,out}}
        &=\ket{\xi}\!\bra{\xi} +i\left(\mathcal{A}(b)\ket{\xi}\!\bra{\xi}-\ket{\xi}\!\bra{\xi}\mathcal{A}(b)^\dagger\right)+\int_{r_1r_2} \mathcal{A}_{r_1r_2}(b)\ket{\xi}\!\bra{\xi}\mathcal{A}^\dagger_{r_1r_2}(b),
    \end{aligned}
\end{equation}
Here, we have defined the spin-space operators
\begin{align}
    \cl{A}(b)& = \bra{\Phi_b} T\ket{\Phi_b}\\
    \cl{A}_{r_1r_2}(b)&=\bra{r_1r_2} T\ket{\Phi_b},
\end{align}
and we note that 
\[
\cl{A}(b) = \int_{r_1,r_2}\braket{\Phi_b|r_1,r_2}\cl{A}_{r_1r_2}(b).
\]
More generally, we must also sum the cut term over any unobserved radiation $X_{\rm rad}$, with $\cl{A}_{r_1r_2,{\rm rad}}(b)=\bra{r_1r_2,X_{\rm rad}}T\ket{\Phi_b}$, although we will not do this here.

To recap, we can construct an optimal witness given the initial prepared state, our chosen measurement axis and a theoretical prediction -- the scattering amplitude -- for the outgoing spin state. The initial state includes knowing the wavepacket profiles, the impact parameter and the initial momentum and spins, at which point we can construct $d_\xi(b)$ and the optimal witness, at least to leading order within our chosen Bell-state family.

We would like to understand how the optimal witness response is related to the concurrence $C(\rho)$. Writing $\rho=\rho_{\rm out,spin}$, we see from eq.~\eqref{eq:phase_optimisation} that
\[
\min_\varphi\Delta w_{\xi,\varphi}=\frac12 P_{\rm single}-\left|\bra{\bar\xi}\rho\ket{\xi}\right|,
\qquad
P_{\rm single}=1-\bra{\xi}\rho\ket{\xi}-\bra{\bar\xi}\rho\ket{\bar\xi},
\]
where $P_{\rm single}$ is the probability of flipping a single spin. The optimised witness is therefore negative precisely when $2|\bra{\bar\xi}\rho\ket{\xi}|>P_{\rm single}$.

We can decompose $\rho=\sum_n\ket{\psi_n}\bra{\psi_n}$, where
\[
\ket{\psi_n}=a_n\ket{\xi}+b_n\ket{\xi_A\bar\xi_B}+c_n\ket{\bar\xi_A\xi_B}+d_n\ket{\bar\xi},
\]
which we have expanded into the basis $\{\ket{\xi},\ket{\xi_A\bar\xi_B},\ket{\bar\xi_A\xi_B},\ket{\bar\xi}\}$, where $\ket{\xi_A\bar\xi_B}$ and $\ket{\bar\xi_A\xi_B}$ are the two single-spin-flip states and $P_{\rm single}=\sum_n(|b_n|^2+|c_n|^2)$. For such a decomposition, the concurrence is given by \cite{Wootters:1997id}
\[
C[\rho]= 2\min_{\{\ket{\psi}\}}\sum_n|a_nd_n-b_nc_n|,
\]
where we minimise over all such decompositions of $\rho$ \cite{Wootters:1997id}.

Since $\bra{\bar\xi}\rho\ket{\xi}=\sum_n a_n^*d_n$ and $2\sum_n|b_nc_n|\leq P_{\rm single}$, the triangle inequality gives a bound
\[
C[\rho]/2\geq|\bra{\bar\xi}\rho\ket{\xi}|-P_{\rm single}/2
\] 
A unitary rotation $\ket{\psi_n}\to\sum_m U_{nm}\ket{\psi_m}$ leaves $\rho$ unchanged, and we can use this freedom to set $a_n=0$ for $n>1$ and write $\sum_n|a_nd_n|=|\bra{\bar\xi}\rho\ket{\xi}|$, giving rise to a second bound since the average concurrence of this particular decomposition bounds the minimum from above
\[
C[\rho]/2\leq|\bra{\bar\xi}\rho\ket{\xi}|+P_{\rm single}/2
\]
Combining these, we then find a bound to all orders,
\[\label{eq:single_spin_bound}
0\leq\min_\varphi\Delta w_{\xi,\varphi}+\frac12 C[\rho]\leq P_{\rm single}.
\]

We would like to know when the single spin flip probability is non-zero, and to this end we define a projector $\Pi_{\rm single}$ onto the two-dimensional single-spin-flip subspace, i.e.
\[
\Pi_{\rm single}\ket{\psi_n} = b_n\ket{\xi_A\bar\xi_B}+c_n\ket{\bar\xi_A\xi_B}.
\]
Using this, we can see that only the cut term contributes to the single spin-flip probability, since
\[
P_{\rm single} = \braket{{\rm in}|S^\dagger \Pi_{\rm single}S|{\rm in}} = \braket{{\rm in}|T^\dagger \Pi_{\rm single}T|{\rm in}},
\]
where we have used $\Pi_{\rm single}\ket{\rm in} = 0$. Using eqs.~\eqref{eq:single_spin_bound} and~\eqref{eq:optimised-witness-response-at-LO}, we then find
\[
\min_\varphi\Delta w_{\xi,\varphi}=-\frac12 C[\rho]+\cl O(T^2),
\qquad
C[\rho]=2|d_\xi(b)|+\cl O(T^2).
\]
As in ref.~\cite{Kowalska:2025qmf}, the leading contribution to the concurrence comes from the interference with the incoming state. At $\cl O(T^2)$, however, the witness can miss entanglement.

For $P_{\rm single}=0$ we recover $-C[\rho]/2$ even for a mixed state, to all orders. When the system is evolved via the $S$-matrix, the single spin-flip probability is zero when the $S$-matrix commutes with the projector $\ket{\xi}\bra{\xi}+\ket{\bar\xi}\bra{\bar\xi}$. In this case, the witness response is exactly $-C[\rho]/2$ to all orders, and the optimal witness is maximally sensitive to entanglement. In other words,
\[
[S,\ket{\xi}\bra{\xi}+\ket{\bar\xi}\bra{\bar\xi}]=0 \implies \min_\varphi\Delta w_{\xi,\varphi}=-C[\rho]/2.
\]
For $\ket{\uparrow\uparrow}$ and $\ket{\uparrow\downarrow}$ this is equivalent to $[S,\sigma_z\otimes\sigma_z]=0$, and for $\ket{++}$ to $[S,\sigma_x\otimes\sigma_x]=0$. As it turns out, this is true in many cases, and in the next section we will see an example in which they hold to all orders.

\section{Applications}
\label{app:Applications}
Using the setup formulated in the previous section we will look into several relevant examples for collider physics, low-energy strong interactions, QED and gravity.

\subsection{Low-energy strong interactions}
\label{app:LowEnergy_Strong}

We can test this phase optimisation with a simple, exactly solvable low-energy example following \cite{Beane:2018oxh}. We consider the spin-space entanglement of a proton-neutron pair in $n_f = 2$ QCD, neglecting the tensor-induced mixing as in \cite{Beane:2018oxh}, and assuming no inelasticity. The scattering operator is known exactly in this case, so we can compare the witness response with the exact entanglement measures. The $S$-matrix is expressed in terms of the real spin-dependent phase shifts $\delta_0,\delta_1$ for total spin $0,1$.

We order the spin factors as proton $A$ and neutron $B$. At fixed centre-of-mass energy, the elastic $s$-wave scattering operator can be written in the Pauli tensor basis of eq.~\eqref{eq:Fano_Amp} as
\[
S_{\rm spin}&=\frac{3e^{2i\delta_1}+e^{2i\delta_0}}{4}\bb 1_{AB}
+\frac{e^{2i\delta_1}-e^{2i\delta_0}}{4}\sum_{j=x,y,z}\sigma_j\otimes\sigma_j,\\
\Delta&=\delta_1-\delta_0.
\]
This form is exact, with the phase shifts supplied as dynamical inputs. The Pauli identity $(\sum_j\sigma_j\otimes\sigma_j)^2=3\bb 1_{AB}-2\sum_j\sigma_j\otimes\sigma_j$, together with the reality of the phase shifts, gives $S_{\rm spin}^\dagger S_{\rm spin}=\bb 1_{AB}$.

The initial state is taken to be the anti-aligned state $\ket\xi=\ket{\uparrow\downarrow}$, with its doubly flipped partner $\ket{\bar\xi}=\ket{\downarrow\uparrow}$. Acting with the Pauli matrices gives
\[
\left(\sum_j\sigma_j\otimes\sigma_j\right)\ket\xi&=-\ket\xi+2\ket{\bar\xi},
\]
and therefore the final state
\[\label{exact_final_state}
S_{\rm spin}\ket\xi
&=e^{i(\delta_1+\delta_0)}\left(\cos\Delta\ket\xi+i\sin\Delta\ket{\bar\xi}\right)
\]
The overall phase cancels from the spin density matrix. Defining $c=\cos\Delta$ and $s=\sin\Delta$, we find
\[
\rho_{\rm out,spin}=c^2\ket\xi\bra\xi+s^2\ket{\bar\xi}\bra{\bar\xi}
+ics\left(\ket{\bar\xi}\bra\xi-\ket\xi\bra{\bar\xi}\right).
\]
In particular, we note that $\bra{\bar\xi}\rho_{\rm out,spin}\ket\xi=ics$ is purely imaginary.

We use the same witness family as in eq.~\eqref{eq:phase_witness}, now specialised to the anti-aligned initial state, whose target is $\ket{\Phi_\varphi}=(\ket{\uparrow\downarrow}+e^{i\varphi}\ket{\downarrow\uparrow})/\sqrt2$. Its squared overlap with the incoming state is $1/2$, so $\bra\xi\bb w_\varphi\ket\xi=0$. Evaluating the outgoing expectation directly gives
\[
\Delta w_{\xi,\varphi}
&=\bra\xi S_{\rm spin}^\dagger\bb w_\varphi S_{\rm spin}\ket\xi
=\frac12-\frac12\left|\cos\Delta+i e^{-i\varphi}\sin\Delta\right|^2\\
&=-\frac12\sin(2\Delta)\sin\varphi.
\]
We can therefore derive the optimal phase and its minimum directly
\[\label{eq:exact_channel_witness}
\min_\varphi\Delta w_{\xi,\varphi}=-\frac12|\sin(2\Delta)|,\qquad
\varphi_{\rm opt}=\frac\pi2\operatorname{sgn}[\sin(2\Delta)]\pmod{2\pi},
\]
when $\sin(2\Delta)\ne0$. When it vanishes, every phase minimises the expectation, and the fixed choices $\varphi=0,\pi$ give zero throughout the evolution and miss all the entangled outputs.

\begin{figure}[htbp]
\centering
\includegraphics[width=\linewidth]{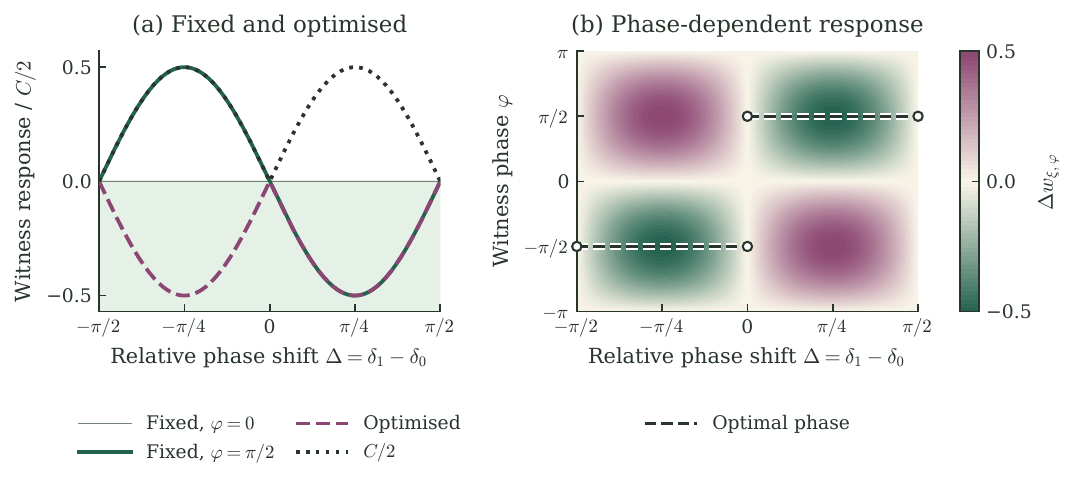}
\caption{Exact witness response for the anti-aligned initial state, with $\Delta=\delta_1-\delta_0$. (a) The witness responses for fixed $\varphi=0,\pi/2$ and the phase-optimised witness. The light shading marks the negative witness expectations. The dotted curve shows half the concurrence, $C/2=-\min_\varphi\Delta w_{\xi,\varphi}$. (b) The witness response over the relative phase shift $\Delta$ and witness phase $\varphi$, with the optimal phases marked by the dashed lines. Open endpoints indicate non-unique minima: at $\Delta=0,\pm\pi/2$, the response vanishes for every $\varphi$.}
\label{fig:exact_witness_response}
\end{figure}

Figure~\ref{fig:exact_witness_response} shows how phase optimisation selects the negative witness response, together with its relation to the concurrence.

To see which correlations are actually measured, it is instructive to expand the witness in the Pauli tensor basis used in the Fano decomposition of eq.~\eqref{eq:Fano_Amp}:
\[
\bb w_\varphi=\frac14\Bigl[&\bb 1_{\rm{a}\rm{b}}+\sigma_z\otimes\sigma_z
-\cos\varphi\left(\sigma_x\otimes\sigma_x+\sigma_y\otimes\sigma_y\right)
+\sin\varphi\left(\sigma_x\otimes\sigma_y-\sigma_y\otimes\sigma_x\right)\Bigr].
\]
This expansion differs from the aligned-preparation witness in eq.~\eqref{eq:bell_witness} because the target here combines $\ket{\uparrow\downarrow}$ and $\ket{\downarrow\uparrow}$, rather than $\ket{\uparrow\uparrow}$ and $\ket{\downarrow\downarrow}$. In particular, the mixed terms have opposite signs, and $\bb w_{\pm\pi/2}$ requires only the three correlations $\sigma_z\otimes\sigma_z$, $\sigma_x\otimes\sigma_y$ and $\sigma_y\otimes\sigma_x$.

We can now compare the witness response directly with the concurrence. For a pure state $\ket\psi=c\ket{\uparrow\downarrow}+is\ket{\downarrow\uparrow}$, the concurrence is easily calculated, and therefore from eq. \eqref{exact_final_state} we find
\[
C[\rho_{\rm out,spin}] = |\sin(2\Delta)| = -2\min_{\varphi}\Delta w_{\xi,\varphi}.
\]
We see then that the entanglement is maximised at $\Delta=\pi/4$ modulo $\pi/2$, where $C=1$, and minimised at $\Delta=0$ modulo $\pi/2$. The optimised witness response is negative for all other nonzero values of $\Delta$ modulo $\pi/2$, and vanishes at $\Delta=0$ modulo $\pi/2$ as expected.

To connect with the amplitude calculation, we keep the overall phase and use $S_{\rm spin}=\bb 1_{\rm{a}\rm{b}}+iT$. We will assume that the phase shifts depend on a small coupling parameter $\varepsilon$, and that $T$ has an expansion in powers of $\varepsilon$. In other words, in the perturbative regime, we can write
\[
\delta_0&=\varepsilon a_0+\mathcal O(\varepsilon^2),\qquad
\delta_1=\varepsilon a_1+\mathcal O(\varepsilon^2),\\
T_\varepsilon&=\frac{\varepsilon}{2}\left[(a_0+3a_1)\bb 1_{\rm{a}\rm{b}}
+(a_1-a_0)\sum_j\sigma_j\otimes\sigma_j\right] =T_\varepsilon^\dagger,
\]
where $T = T_\varepsilon + \cl{O}(\varepsilon^2)$.

Using the Fano decomposition of eq.~\eqref{eq:Fano_Amp} for $T_\varepsilon$, only the double-spin terms contribute to the matrix element in eq.~\eqref{eq:double_spin_flip}. For this channel, $C_{ij}=\varepsilon(a_1-a_0)\delta_{ij}/2$, and we find
\[
d_\xi&=\bra{\bar\xi}T_\varepsilon\ket\xi
=C_{xx}+C_{yy}+i(C_{yx}-C_{xy})\\
&=\varepsilon(a_1-a_0).
\]
The leading witness response is then, as in eq.~\eqref{eq:phase-dependent-witness-response},
\[
\Delta w_{\xi,\varphi}
&=i\bra\xi[\bb w_\varphi,T_\varepsilon]\ket\xi+\mathcal O(\varepsilon^2)
=\operatorname{Im}(e^{-i\varphi}d_\xi)+\mathcal O(\varepsilon^2),\\
\min_\varphi\Delta w_{\xi,\varphi}&=-|d_\xi|+\mathcal O(\varepsilon^2),
\]
in agreement with the general phase-optimised response. Expanding the exact minimum in the relative phase itself gives
\[
-\frac12|\sin(2\Delta)|=-|\Delta|+\mathcal O(|\Delta|^3).
\]
The absence of a quadratic term here does not exclude second-order corrections in a physical coupling, since the phase shifts themselves can contain such corrections.

This is an exact unitary spin-channel example, free of the issues of defining momentum wavepackets and their associated complications. In essence, this construction applies when the phase shifts are constant over the range of momenta in the incoming packet, so that the spin channel is effectively decoupled from the orbital dynamics. In this case, the witness response is determined entirely by the relative phase $\Delta$ between the two spin channels, and the optimal witness can be constructed directly from this phase. The exact result shows that the witness response captures the entanglement generated by the scattering process, and that the optimal phase choice is crucial for detecting this entanglement.

\subsection{Witnesses in particle decays}
\label{app:DecayWitnesses}

\paragraph{CP violation in scalar decays}
Let us consider the decay of a heavy scalar $\Phi$ into a fermion pair through a possibly CP-violating interaction, relevant for several phenomenological applications~\cite{Altakach:2022ywa,Ma:2023yvd,Lee:2026wlk,Altakach:2026fpl,Liu:2025iwh,Viaux:2026skf}. The Lagrangian can be modelled by
\begin{align}
    {\LL}_{\rm int} = - y_t \Phi \bar{\psi} \left(\cos\delta + i \gamma^5 \sin \delta \right) \psi
\end{align}
This interaction generates the post-normalised state 
\begin{align}
    \rho = \frac12 
    \begin{pmatrix}
         0&0&0&0\\
         0&1&e^{-i\chi}&0\\
         0&e^{i\chi}&1&0\\
         0&0&0&0
    \end{pmatrix}.
    \qquad
    e^{i\chi(\delta,\beta)} = \frac{\beta\cos\delta + i \sin\delta}{\beta\cos\delta-i\sin\delta}
    \qquad
    \text{and}
    \quad
    \beta = \sqrt{1-\frac{4m_\psi^2}{m_\Phi^2}}.
\end{align}
where $\beta$ is the fermion velocity. In the non-relativistic limit, we have $\beta\to 0$.
This state is exactly the one we have studied before for $|\xi\rangle =\ket{\uparrow\downarrow}$ and 
$|{\bar\xi}\rangle =\ket{\downarrow\uparrow}$  and $\varphi = \chi(\beta,\delta)$. Hence, the decay of a scalar through this interaction induces the following final state
\begin{align}
\ket{\Phi_{\chi}} = 
\frac{\ket{\uparrow\downarrow}+e^{i\chi}\ket{\downarrow\uparrow}}{\sqrt2}.
\end{align}
We can use this example to illustrate the \textit{phase optimisation} of section~\ref{sec:optimal_witness}, by which we mean choosing the phase of the witness family in eq.~\eqref{eq:phase_witness} to minimise its expectation value for a given state. For the decay state above, whose relative phase is $\chi$, we find
\[
\braket{\Phi_\chi|\bb w_\varphi|\Phi_\chi}=-\frac12\cos(\chi-\varphi).
\]
The minimum is $-1/2$ at $\varphi=\chi$ modulo $2\pi$, while a fixed choice can give a non-negative expectation even for this maximally entangled state. The phase we vary belongs to the witness, while the physical phase $\chi$ is fixed by the decay.

\paragraph{$Z$-boson decay}
A more involved case is the decay of a massive vector boson. The $Z\to f\bar{f}$ in the SM is given by~\cite{Cheng:2024rxi}
\begin{align}
    {\cal M}^\sigma_{a\bar{a}} = \frac{e}{s_W c_W} \varepsilon^{\mu}_\sigma(k) \bar{u}_a(p_1) \gamma_\mu (g_L P_L + g_R P_R)v_{\bar{a}}(p_2).
\end{align}
where the boson can have polarizations $\sigma=0,\pm1$ and 
where $P_{L,R} = \frac12(\mathds{1}\mp \gamma_5)$. The couplings are related to the mixing angle by $g_L = -1/2+s_W^2$ and $g_R = s_W^2$. Momentum conservation implies that $k=p_1+p_2$. If we want to recover the decay solely through a vector current (not axial), we set $g_L=g_R$. Typically, at colliders, one would sum over the initial helicities to have an unpolarised $Z$-boson decay and leading to a mixed state. We will, however, separately consider the decays for longitudinal and transverse polarised bosons:
\begin{align}
    \varepsilon_\pm^\mu(k) = \frac{1}{\sqrt{2}}(0,1,\pm i,0)\qquad
    \varepsilon_0^\mu(k) = \frac{1}{m_Z}(k_z,0,0,E).
\end{align}
In the $Z$-boson rest frame and \textit{massless limit}, we have the following density matrices
\begin{align}
    \rho_{\sigma=0} &= \frac{1}{g_L^2+g_R^2}
    \begin{pmatrix}
         0&0&0&0\\
         0&g_R^2&g_L g_R&0\\
         0&g_Lg_R&g_L^2&0\\
         0&0&0&0
    \end{pmatrix}
    \\
    \rho_{\sigma=\pm} &= 
    \frac{1}{g_L^2(1\mp\cos\theta)^2+g_R^2(1\pm\cos\theta)^2}
    \begin{pmatrix}
         0&0&0&0\\
         0&g_R^2(1\pm\cos\theta)^2&g_L g_R\sin^2\theta&0\\
         0&g_Lg_R\sin^2\theta&g_L^2(1\mp\cos\theta)^2&0\\
         0&0&0&0
    \end{pmatrix}
\end{align}
where all of them are pure states and admit a ket representation, which is automatically Schmidt diagonal.
\begin{align}
    \rho_{\sigma=\pm} = \ket{\psi_{\sigma=\pm}}\bra{\psi_{\sigma=\pm}} \qquad \ket{\psi_{\sigma=\pm}} = \frac{g_R(1\pm\cos\theta)\ket{\uparrow\downarrow}+g_L(1\mp\cos\theta)\ket{\downarrow\uparrow}}{\sqrt{g_R^2(1\pm\cos \theta)^2+g_L^2(1\mp\cos \theta)^2}}
\end{align}
The concurrence of the out-states is
\begin{align}
    C[\rho_{\sigma=0}] &= \frac{2|g_Rg_L|}{g_R^2+g_L^2}\\
    C[\rho_{\sigma=\pm}] &= \frac{2|g_Rg_L|(1-\cos^2\theta)}{g_R^2(1\pm\cos\theta)^2+g_L^2(1\mp \cos \theta)^2}
\end{align}
In all cases, the entanglement witness $\bb w_{\xi=\ket{\uparrow\downarrow},\chi}$ is optimal at either $\chi=0$ or $\chi=\pi$ depending on the relative sign of $g_L$ and $g_R$.   

\subsection{Elastic Scattering in QED}
\label{sec:EMWitness}

We can now use the photon amplitude in eq.~\eqref{eq:electromagnetic_spin_amplitude} to compute the witness response. We take two distinguishable fermions with masses $m_1$ and $m_2$ and charges $e_1=e_2=e$. In the centre-of-mass frame the reference momenta are $\bar p_{\rm a}=(E_1,0,0,p)$ and $\bar p_{\rm b}=(E_2,0,0,-p)$. With $s=(\bar p_{\rm a}+\bar p_{\rm b})^2>(m_1+m_2)^2$, we can write the kinematics in terms of the relative Lorentz factor $\gamma=\bar p_{\rm a}\cdot\bar p_{\rm b}/(m_1m_2)$ as
\[
s=m_1^2+m_2^2+2m_1m_2\gamma,
\qquad
E_{1,2}=\frac{s\pm(m_1^2-m_2^2)}{2\sqrt{s}},
\qquad
p=\frac{m_1m_2}{\sqrt{s}}\sqrt{\gamma^2-1}.
\]
The spins are as in appendix~\ref{sec:SpinAmplitudes}, and we write the separation as ${\bm b}=b(\cos\phi_b,\sin\phi_b,0)$, with the angle $\phi_b$ specifying the direction of separation.

For an explicit packet choice within the construction of section~\ref{sec:ExactPackets}, we take real, positive Gaussian profiles specified directly in the initial state
\[
|\psi_{\rm a}(p_1)|^2\dd\Phi(p_1)
=\frac{\dd^3{\bm p}_1}{(2\pi\sigma^2)^{3/2}}
\exp\left[-\frac{|{\bm p}_1-p\hat z|^2}{2\sigma^2}\right],
\]
and similarly for particle ${\rm b}$ with centre $-p\hat z$. $\sigma^2$ is the variance of each Cartesian momentum component in the preparation frame. This choice is invariantly normalised as required above, with the relative displacement still supplied by the separate impact-parameter phase. Note that this specifies a different finite-width profile from the covariant exponential example in eq.~\eqref{eq:gaussian_packets}, since we are explicitly working in a particular frame. 

We want to insert our electromagnetic amplitude into the optimal witness response formula, however as we saw the quantity we really need is $d_\xi$, since the leading response derived in~\cref{sec:PhaseOptimisedResponse} gives
\[\label{eq:em_phase_response}
\Delta w_{\xi,\varphi}
=i\bra\xi[\bb w_\varphi,\A^{\rm em}]\ket\xi+\mathcal O(e^4)
=\operatorname{Im}\left(e^{-i\varphi}d_\xi\right)+\mathcal O(e^4),\qquad
d_\xi\coloneqq\bra{\bar\xi}\A^{\rm em}\ket\xi.
\]
Recall that the amplitude can be Fano decomposed as in~\cref{eq:Fano_Amp}, with the double-spin Pauli coefficients $C_{ij}$ real due to the hermitian nature of $\A^{\rm em}$. The witness response is therefore determined by the imaginary part of $e^{-i\varphi}d_\xi$, where the double-spin-flip amplitude $d_\xi$ is a linear combination of the $C_{ij}$.

For the aligned and transverse preparations of section~\ref{sec:QuantumWitnesses}, we find
\[
d_\parallel&=\bra{\downarrow\downarrow}\A^{\rm em}\ket{\uparrow\uparrow}
=C_{xx}-C_{yy}+i(C_{xy}+C_{yx}),\\
d_\perp&=\bra{--}\A^{\rm em}\ket{++}
=C_{zz}-C_{yy}-i(C_{yz}+C_{zy}),
\]
where $C_{ij}=\frac14\Tr{(\sigma_i\otimes\sigma_j)\A^{\rm em}(b)}$ are the spin-spin Pauli coefficients of the smeared electromagnetic operator defined in eq.~\eqref{eq:spin_packet_amplitude}. Note that these coefficients include the momentum and wavepacket integrals. At $\varphi=0$, the witness in eq.~\eqref{eq:bell_witness} gives
\[
\Delta w_\parallel=C_{xy}+C_{yx}+\mathcal O(e^4),\qquad
\Delta w_\perp=-(C_{yz}+C_{zy})+\mathcal O(e^4),
\]
where we have used the fact that $C_{ij}$ are real due to the hermitian nature of the amplitude.

We see then that the same witness probes different spin correlations for the two initial preparations, and in each case it measures the imaginary part of the corresponding double-spin-flip amplitude.

To obtain a simple analytic result, we first consider well-separated, narrow packets satisfying
\[\label{eq:em_packet_hierarchy}
b^{-1}\ll\sigma\ll\min(p,m_1,m_2),\qquad \mu b\ll1.
\]
This enforces a hierarchy of scales, with the impact parameter $b$ much larger than the packet width $\sigma^{-1}$ and the momentum spread $\sigma$ much smaller than the incoming momentum and both masses. The infrared regulator $\mu$ is taken to be small compared to the inverse separation. These choices let us probe the spin entanglement generated at long range.

We can extract the leading spin tensor by evaluating the currents about the natural, symmetric transfer configuration \cite{Moynihan:2026xmv} ${\bm p}_1=p\hat z-{\bm q}/2$, ${\bm p}_1'=p\hat z+{\bm q}/2$, with opposite spatial momenta for the second fermion, and the energies fixed by the on-shell conditions. 
Expanding eq.~\eqref{eq:electromagnetic_spin_amplitude} for $\mu\ll|{\bm q}|\ll\min(p,m_1,m_2)$ gives the leading unscreened spin--spin part
\[\label{eq:em_leading_spin_tensor}
\M^{\rm em}_{\rm ss}
&=\frac{2e^2\sqrt{s}}{\sqrt{s}+m_1+m_2}
\frac{(q_y\sigma_x-q_x\sigma_y)\otimes(q_y\sigma_x-q_x\sigma_y)}{|{\bm q}|^2}\\
&\quad+e^2\sigma_z\otimes\sigma_z+\mathcal O\left(\frac{e^2|{\bm q}|^2}{\min(m_1,m_2)^2}\right).
\]
Writing ${\bm q}=q(\cos\theta,\sin\theta,0)$, the tensor in the first term contains an isotropic part and a quadrupole part:
\[
\frac{(q_y\sigma_x-q_x\sigma_y)\otimes(q_y\sigma_x-q_x\sigma_y)}{q^2}
&=\frac12(\sigma_x\otimes\sigma_x+\sigma_y\otimes\sigma_y)\\
&~~-\frac12\cos(2\theta)(\sigma_x\otimes\sigma_x-\sigma_y\otimes\sigma_y)\\
&~~-\frac12\sin(2\theta)(\sigma_x\otimes\sigma_y+\sigma_y\otimes\sigma_x).
\]
We now insert this spin tensor into eq.~\eqref{eq:spin_packet_amplitude}, whose impact-parameter phase Fourier transforms the transverse momentum transfer ${\bm q}$ to the separation ${\bm b}$. The integrals are evaluated explicitly in appendix~\ref{app:ImpactIntegrals}, and we find that the part that survives the wavepacket suppression is the quadrupole part, giving the leading spin--spin term as
\[\label{eq:em_separated_spin}
\A^{\rm em}_{\rm ss}(b)&=K_{\rm em}\Bigl[\cos(2\phi_b)(\sigma_x\otimes\sigma_x-\sigma_y\otimes\sigma_y)\\
&\hspace{14mm}+\sin(2\phi_b)(\sigma_x\otimes\sigma_y+\sigma_y\otimes\sigma_x)\Bigr]
+\mathcal O(e^4,\sigma^2).
\]
The coefficient is
\[
K_{\rm em}=\frac{\sqrt{s}}{\sqrt{s}+m_1+m_2}\,
\frac{e^2}{4\pi b^2m_1m_2\sqrt{\gamma^2-1}}.
\]
Here $\mathcal O(e^4,\sigma^2)$ denotes higher-order coupling and narrow-packet corrections, with the separated-packet limits discussed above understood. This gives
\[
d_\parallel=2K_{\rm em}e^{2i\phi_b}+\mathcal O(e^4,\sigma^2),\qquad
d_\perp=K_{\rm em}\cos(2\phi_b)+\mathcal O(e^4,\sigma^2),
\]
so the fixed-witness responses are
\[\label{eq:em_separated_response}
\Delta w_\parallel=2K_{\rm em}\sin(2\phi_b)+\mathcal O(e^4,\sigma^2),\qquad
\Delta w_\perp=\mathcal O(e^4).
\]
The aligned result is leading order both in the coupling and in the packet hierarchy, where $\mathcal{O}(\sigma^2)$ is a shorthand for terms like $\sigma^2/m_i^2, \sigma^2/p^2$ etc. Since the prefactor is positive, the fixed witness detects a negative leading response when $\sin(2\phi_b)<0$, while its zeros and positive values leave the entanglement undecided. The $b^{-2}$ fall-off describes the long-range spin interaction, and there is no a priori justification for continuing to overlapping packets and short range interactions.

\begin{figure}[htbp]
\centering
\includegraphics[width=\linewidth]{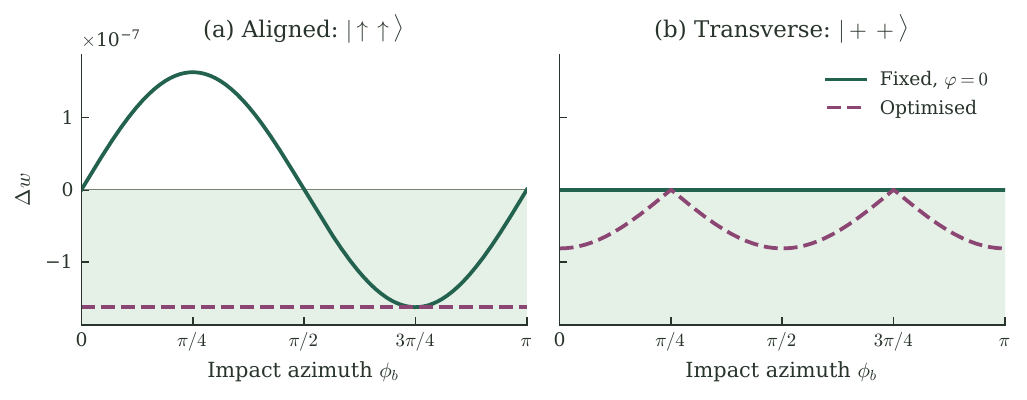}
\caption{Leading electromagnetic witness responses $\Delta w$ for $m_2=2m_1$, $s=16m_1^2$, $m_1b=100$ and $e^2=4\pi/137$, in the separated-packet regime of eq.~\eqref{eq:em_packet_hierarchy}.}
\label{fig:em_witness_response}
\end{figure}

For the chosen packets the transverse response at $\varphi=0$ vanishes at tree level even if we keep the full momentum transfer dependence. To see this, we note that a rotation by $\pi$ about the beam axis takes $\bm b$ to $-\bm b$ and changes the sign of both $C_{yz}$ and $C_{zy}$. The Gaussian packets we are using are invariant under this rotation, and since the direct spin--spin integrands are real apart from the Fourier phase, we also have $C_{ij}(-\bm b)=C_{ij}(\bm b)^*$. Combining these two observations gives $C_{yz}=-C_{yz}^*$ and $C_{zy}=-C_{zy}^*$. This means that the hermitian nature of $\cl{A}^{\rm em}$ forces both to vanish explicitly and a non-trivial witness response is delayed to higher orders.

We can nevertheless detect a real double-spin-flip amplitude by choosing an optimal witness as in~\eqref{eq:em_phase_response}. For $d_\xi\ne0$, choosing $\varphi=\arg d_\xi+\pi/2$ gives
\[
\min_\varphi\Delta w_{\xi,\varphi}&=-|d_\xi|+\mathcal O(e^4),\\
\min_\varphi\Delta w_{\parallel,\varphi}&=-2K_{\rm em}+\mathcal O(e^4,\sigma^2),\\
\min_\varphi\Delta w_{\perp,\varphi}&=-K_{\rm em}|\cos(2\phi_b)|+\mathcal O(e^4,\sigma^2).
\]
Figure~\ref{fig:em_witness_response} shows how changing the phase exposes spin correlations missed by the fixed witness. There are two points where the witness vanishes, where the impact parameter azimuth is $\pi/4$ or $3\pi/4$. However, the amplitude in~\cref{eq:em_separated_spin} is clearly non-zero at both points, and yet somehow doesn't generate any entanglement. For this to be true, it must be the case that the action of the spin--spin amplitude on this particular state agrees with that of local spin generators at this order. To see this, we note that at those points the amplitude can be written 
\[\label{eq:em_separated_spin_local}
\A^{\rm em}_{\rm ss}(b)\ket{++} &\simeq \pm K_{\rm em}(\sigma_x\otimes\sigma_y+\sigma_y\otimes\sigma_x)\ket{++}\\
&= \pm K_{\rm em}(\mathds{1}\otimes\sigma_y+\sigma_y\otimes\mathds{1})\ket{++},
\]
so that to first order in this amplitude the transverse state remains separable, and hence generates no entanglement.

As an aside, it is interesting to note that the leading aligned response at fixed $\gamma$ and $m_2b$ vanishes in the heavy-mass limit:
\[
\min_\varphi\Delta w_{\parallel,\varphi}
\sim -\frac{e^2}{4\pi(m_2b)^2\sqrt{\gamma^2-1}}\frac{m_2}{m_1}.
\]
\subsection{High-energy scattering of polarised fermions}

The elastic scattering considered in the last section provides a simple example where entanglement can be generated by long range, small-momentum-transfer interactions. However, we also expect entanglement to be generated in the high-energy regime too, in the kinds of scattering events measured by colliders. We will therefore consider scattering where $s,-t\gg m_i^2$, and where, in the centre of mass frame, we have 
\[
0 \leq -t =|\bm{q}|^2 \leq 4p^2\simeq s,
\]
where we note that $|\bm{q}|^2 = 2p^2(1-\cos\theta)$. We wish to evaluate the same amplitude as in the elastic section, scattering two distinguishable fermions, just in the high energy regime. Let's consider the leading order amplitude in eq. \eqref{eq:amp_b} as an operator on spin space. In this case, the amplitude is integrated against the wavefunction
\[
\int d\Phi_q~
&\psi_a^*(p_1+q)\psi_a(p_1)
\psi_b^*(p_2-q)\psi_b(p_2)\,f(p,q)
\\
&=\int d\Phi_q~
\left|\psi_a\!\left(p_1+\frac q2\right)\right|^2
\left|\psi_b\!\left(p_2-\frac q2\right)\right|^2e^{-\bm{q}^2/(4\sigma^2)}
\tilde f(p,q),
\]
where $\tilde f$ has absorbed some irrelevant factors.

In the small momentum transfer case, the exponential factor $e^{-\bm{q}^2/(4\sigma^2)}$ approaches unity whenever $|\bf q|\ll \sigma $, precisely in the regime where $q \sim b^{-1}$ and our packets are well-separated by $b\gg\sigma^{-1}$. In the high energy regime, things are different, since we now consider $|\bm{q}|\gg \sigma $, meaning $e^{-\bm{q}^2/(4\sigma^2)}$ approaches zero, and the witness that is linear in the amplitude is exponentially suppressed. In order to probe the high energy regime, we fix the outgoing momenta $p_1^\prime,p_2^\prime$ at large momentum transfer. Choosing the outgoing momenta such that the unscattered contribution is negligible (exponentially suppressed as above) compared with the scattered contribution, the normalised outgoing spin state is
\[
\ket{\psi_{\rm out}(p_1',p_2')}
=\frac{\bra{p_1'p_2'}S\ket{\Phi_b,\xi}}
{\left\|\bra{p_1'p_2'}S\ket{\Phi_b,\xi}\right\|}
\simeq \frac{i\cl A_{p_1',p_2'}(b)\ket{\xi}}{\sqrt{\bra{\xi}
\cl A^\dagger_{p_1',p_2'}\,
\cl A_{p_1',p_2'}
\ket{\xi}}},
\]
where we have normalised appropriately, since we are projecting onto definite momentum \cite{Gargalionis:2025iqs}, and where
\[
\cl A_{p_1',p_2'}
=
\int_{p_1,p_2}
\psi_a(p_1)\psi_b(p_2)
e^{ib\cdot p_1/\hbar}
\hat\delta^4(p_1+p_2-p_1'-p_2')
\cl M(p_1',p_2';p_1,p_2).
\]
Since the expectation value of the witness vanishes on our initial spin state, the witness response for the specific outgoing momenta is given by the cut term to leading order, and expressed as
\[
\Delta w
=
\frac{\bra{\xi}
\cl A^\dagger_{p_1',p_2'}\,
\bb w\,
\cl A_{p_1',p_2'}
\ket{\xi}}{\bra{\xi}
\cl A^\dagger_{p_1',p_2'}\,
\cl A_{p_1',p_2'}
\ket{\xi}}
\]
The important distinction is that the wavefunctions appearing in each amplitude are evaluated only at the incoming momenta, and therefore there is no factor of $e^{-{\bm q}^2/(4\sigma^2)}$ suppressing the high-energy contribution. As before, we take the wavepackets to be peaked about $\bar{p}_1^\mu = (E_1,0,0,p)$ and $\bar{p}_2^\mu = (E_2,0,0,-p)$, and we choose the outgoing momenta such that $p_1'+p_2'=\bar p_1+\bar p_2$.
For overlapping wavepackets with $\sigma\ll p,|\bm q|$, we can pull the amplitude out of the integral provided it varies little over the width of the packets\footnote{To see this, we write $p_1=\bar p_1+\delta p$, where momentum conservation and the on-shell conditions fix $\delta p^0=0$ in the centre of mass frame. Expanding the photon propagator about $t=q^2$, we find
\[
\frac{1}{(q-\delta p)^2}
=\frac{1}{t}\left(1+\frac{2q\cdot\delta p}{t}+\cdots\right).
\]
Since $|\delta\bm p|\sim\sigma$, the first correction is of order $\sigma/|\bm q|$, while corrections to the incoming spinors are of order $\sigma/p$.}. To leading order we then need only evaluate
\[
\cl M_0(p_1',p_2')
=
\cl M(p_1',p_2';\bar p_1,\bar p_2),
\]
where $q=p_1'-\bar p_1$ and $t=q^2$. The remaining integral is the same for each spin configuration and therefore cancels during normalisation.

Let's take both spins along $x$, i.e. $\ket{\xi_\perp}=\ket{++}$, and consider scattering in the $yz$ plane, with
\[
\bm p_1'=-\bm p_2'=p(0,\sin\theta,\cos\theta).
\]
Using the same spin axes of section~\ref{sec:EMWitness},  we boost the rest-frame spinors along the respective momenta. Since the spins are quantised perpendicular to the scattering plane, a single spin flip would violate parity. We are therefore left with only two amplitudes: $\mathcal M_{\pm\pm}=\langle\pm\pm|\mathcal M_0|++\rangle$. Inserting the transverse witness of eq.~\eqref{eq:phase_witness}, we then obtain
 \[
\Delta w_{\perp,\varphi}
&=-\frac{\operatorname{Re}\big(e^{-i\varphi}\cl M_{--}\cl M_{++}^*\big)}
{|\cl M_{++}|^2+|\cl M_{--}|^2},\\
\min_\varphi\Delta w_{\perp,\varphi}
&=-\frac{|\cl M_{++}\cl M_{--}|}{|\cl M_{++}|^2+|\cl M_{--}|^2}
=-\frac C2.
\]
Here we have used the fact that the witness expectation vanishes on $\ket{++}$. We see then that, as in section~\ref{app:LowEnergy_Strong}, we can read off the concurrence directly from the optimal witness, in this case at fixed outgoing momenta.

Taking the high energy limit of eq.~\eqref{eq:electromagnetic_spin_amplitude}, we find
\[
\cl M_{--}\simeq\cl M_{++}\frac{t}{2s+t}e^{-2i\theta},
\qquad
\Delta w_{\perp,\varphi}^{\rm HE}
\simeq-\frac{t(2s+t)\cos(\varphi+2\theta)}{(2s+t)^2+t^2}.
\]
Since $t/(2s+t)<0$, the phase-optimised witness has  $\varphi=\pi-2\theta$ and gives
 \[
\min_\varphi\Delta w_{\perp,\varphi}^{\rm HE}
\simeq -\frac12\left(\frac{s^2-(s+t)^2}{s^2+(s+t)^2}\right).
\]
In this form, it is clear where the entanglement is maximised: when  $t=-4p^2\simeq-s$, at exact backward scattering,  the state is maximally entangled in the high-energy limit and $\min_\varphi\Delta w_{\perp,\varphi}^{\rm HE}=-1/2$. Although the witness vanishes  in the formal limit $t/s\to0$, the point $t=0$ lies outside the high energy regime. It is interesting to compare this with the results of ref.~\cite{Cheng:2025zaw}, where the concurrence was studied for elastic electron-proton scattering with both beams fully polarised along $x$. Identifying $Q^2=-t$, we find that the concurrence of the state in eq.~(9) of that reference is precisely $-2\min_\varphi\Delta w_{\perp,\varphi}^{\rm HE}$. Interestingly, at backward scattering in this limit, our fixed witness takes its largest possible \textit{positive} value, $\Delta w_{\perp,0}^{\rm HE}=1/2$, while choosing $\varphi=\pi$ gives $-1/2$.

\subsection{Gravitational witness response}
\label{sec:GRWitness}
\begin{figure}[htbp]
\centering
\includegraphics[width=\linewidth]{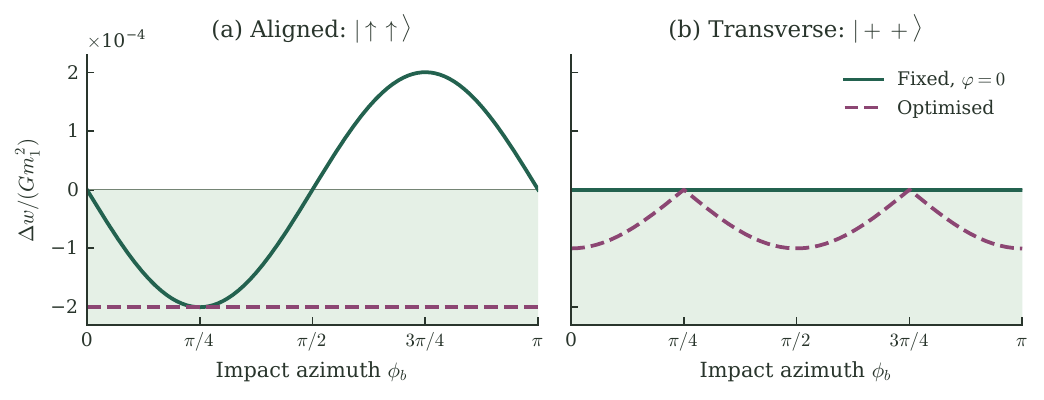}
\caption{Leading gravitational witness responses per $Gm_1^2$ versus impact azimuth for $m_2=2m_1$, $s=16m_1^2$ and $m_1b=100$, in the separated-packet regime of eq.~\eqref{eq:em_packet_hierarchy}.}
\label{fig:grav_witness_response}
\end{figure}

We now replace the photon by a graviton, keeping the two distinguishable fermions and their incoming spin states as in section~\ref{sec:EMWitness}. The longitudinal spin tensor comes from the current contraction alone, so we find in the gravity case
\[
\M^{\rm grav}_{\rm ss}
&\simeq -4\pi Gm_1m_2
\Biggl[
\frac{2\sqrt{s}\,(2\gamma{-}1)}{\sqrt{s}{+}m_1{+}m_2}
\frac{(q_y\sigma_x{-}q_x\sigma_y)\otimes(q_y\sigma_x{-}q_x\sigma_y)}{|{\bm q}|^2} +\gamma\,\sigma_z\otimes\sigma_z\Biggr].
\]
Fourier transforming the amplitude into impact parameter space as before, we find
\[\label{eq:grav_separated_spin}
\A^{\rm grav}_{\rm ss}(b)&\simeq K_{\rm grav}
\Bigl[\cos(2\phi_b)(\sigma_x\otimes\sigma_x-\sigma_y\otimes\sigma_y)\\
&\hspace{14mm}+\sin(2\phi_b)(\sigma_x\otimes\sigma_y+\sigma_y\otimes\sigma_x)\Bigr],
\]
where
\[
K_{\rm grav}=-\frac{\sqrt{s}}{\sqrt{s}+m_1+m_2}\,
\frac{G(2\gamma-1)}{b^2\sqrt{\gamma^2-1}}.
\]
The coefficient of this operator is $-4\pi Gm_1m_2(2\gamma-1)/e^2$ times the electromagnetic coefficient $K_{\rm em}$, and is negative above threshold. For the two initial states under consideration, we find
\[
d_\parallel\simeq 2K_{\rm grav}e^{2i\phi_b},\qquad
d_\perp\simeq K_{\rm grav}\cos(2\phi_b).
\]
At $\varphi=0$ the witness measures their imaginary parts, so to leading order we find
\[
\Delta w_\parallel\simeq 2K_{\rm grav}\sin(2\phi_b),\qquad
\Delta w_\perp=\mathcal O(G^2).
\]
mimicking the electromagnetic case. The fixed aligned witness therefore detects entanglement for $\sin(2\phi_b)>0$ at sufficiently weak coupling. In particular, at $\phi_b=\pi/4$ the aligned double flip is purely imaginary and negative, so the fixed witness already gives the most negative response. For $d_\xi\ne0$, choosing $\varphi=\arg d_\xi+\pi/2$ gives the phase-optimised responses
\[
\min_\varphi\Delta w_{\parallel,\varphi}\simeq-2|K_{\rm grav}|,\qquad
\min_\varphi\Delta w_{\perp,\varphi}\simeq-|K_{\rm grav}|\left|\cos(2\phi_b)\right|.
\]
Figure~\ref{fig:grav_witness_response} shows the angular dependence for the same masses, $s$ and $b$ as in figure~\ref{fig:em_witness_response}. At $\phi_b=0$, for instance, both fixed responses vanish at this order, but the optimal witness phase detects the real double flip for either initial state.

\section{Scattering and Entanglement on classical gravitational backgrounds}
\label{sec:ClassicalBackground}
In the previous section, we found that graviton exchange at tree-level can generate spin-entanglement, and that this entanglement can be certified by a witness operator, the optimised expectation value of which is negative whenever spin entanglement is generated at order $G$. We would like to ask how much we can interpret this observable result as a test of the quantum effects in gravity itself, following initial suggestions made by Feynman, and more recently by e.g. Bose et al. \cite{Bose:2017nin} and Marletto and Vedral \cite{Marletto:2017kzi}. Both proposals rely on the conclusion that, with an assumption of locality, a classical gravitational mediator cannot generate entanglement between initially separable systems. This idea has been recently challenged, in particular in work by Aziz and Howl \cite{Aziz:2025ypo}, who have suggested that quantum matter in a classical gravitational background can become entangled through virtual matter propagation, such that the observation of matter entanglement alone needn't imply a quantum gravitational mediator. This claim has prompted several objections of its own, including arguments that the entangling channel is associated with matter propagation rather than gravity \cite{Marletto:2025asw,Marletto:2025fpm,Vidal:2026vml}, or that the inferred entanglement depends on the truncation, postselection, or Hilbert-space decomposition used in describing the final state \cite{Marletto:2025asw,Marletto:2025fpm,Gundhi:2026eqw}.

We will not weigh in on this debate here, but we shall at least show that for the specific system under consideration here, a negative witness expectation value is not possible for two distinct fermions in a classical gravitational field.  In particular, we do not make any particular claim as to the origin of the gravitational field, save for the fact that it allows for an $S$-matrix to be defined, i.e. has sensible in and out asymptotic states. Notably, this can include the gravitational field of the quantum particles themselves, presumably generated by the semi-classical Einstein equations
\[
G_{\mu\nu} =8\pi G \left(\braket{\bb T_{\mu\nu}^a} + \braket{\bb T_{\mu\nu}^b}\right),
\]
where $\bb T_{\mu\nu}^i$ is the stress-energy operator associated to a fermion of species $i$. If the metric depends on the initial state (which we will take to be a product state following section \ref{sec:PhaseOptimisedResponse}), we take $g_{\mu\nu}^{\rm cl}$ to be the corresponding solution of the semi-classical Einstein equations, given that state, in the following.

First, we note that a local action for a fermion of species $a,b$ minimally coupled to a background field is additive in the species
\[
I[\psi^a,\psi^b,g_{\mu\nu}^{\rm cl}] = I[\psi^a,g_{\mu\nu}^{\rm cl}] + I[\psi^b,g_{\mu\nu}^{\rm cl}].
\]
This additivity persists even when the metric is derived from the evolving quantum state of both fermions, semi-classically using Einsteins equations above. Although gravitational backreaction couples their equations of motion, the metric remains a c-number field for each solution, and the matter Hamiltonian remains a sum of operators acting separately on the two fermion species. In particular, this ensures that the $S$-matrix factorises, since the Hamiltonians for each species commute $[\bb H_{I,a}(x)\otimes \bb 1_b,\bb 1_a\otimes\bb H_{I,b}(y)] = 0$, and we have 
\[
S_{ab} &= \cl T\exp\left[-i\int d^4x \left(\bb H_{I,a}(x)\otimes \bb 1_b+\bb 1_a\otimes\bb H_{I,b}(x)\right)\right] \\&= \cl T\exp\left[-i\int d^4x ~\bb{H}_{I,a}(x)\right]\otimes\cl T\exp\left[-i\int d^4x ~\bb{H}_{I,b}(x)\right]\\
&= S_a\otimes S_b
\]
The evolved density matrix is then given by 
\[
\rho_{\rm out} = S_{\rm ab}(\rho_{\rm in,a}\otimes\rho_{\rm in,b})S^\dagger_{\rm ab} = \rho_{\rm out,a}\otimes\rho_{\rm out,b},
\]
where we have assumed an initially factorised density matrix and $\rho_{\rm out,a} = S_{\rm a}\rho_{\rm in,a}S^\dagger_{\rm a}$. We see then that propagation in the common classical background cannot generate entanglement between the two fermion species. This is immediately visible to the optimal witness. Assuming that the out-state contains just one fermion of each species, we see that the spin part remains factorised after tracing out momentum
\[
\rho_{\rm out}^{\rm spin} = \Tr{\rho_{\rm out}}_{p_a,p_b} = \rho_{a,\rm out}^{\rm spin}\otimes\rho_{b,\rm out}^{\rm spin},
\]
which, since $\langle\mathbb w_\varphi\rangle_{\rm in}=0$ for the prepared state we are considering (see section~\ref{sec:PhaseOptimisedResponse}), implies that 
\[
\langle \Delta\mathbb w_\varphi\rangle_{\rm cl}\ge0.
\]
Note that this holds for all angles $\varphi$ and hence true of the optimised witness as well. Note also that this does not forbid spin-momentum entanglement, just not across species, and in general we will have 
\[
\rho_i^{\rm out}
\neq
\rho_{i,\rm spin}\otimes\rho_{i,\rm mom}.
\]
A negative witness expectation value does not imply anything in particular about the mediator of entanglement, only certifying that it is present.

\section{Discussion}
\label{sec:Conclusion}
We have developed a framework for deriving entanglement observables directly from scattering amplitudes. In particular, the bound in eq.~\eqref{eq:single_spin_bound} allows us to quantify how much information about the concurrence can be extracted from measurements of the witness. Defining $w_{\min}$ and $w_{\max}$ as the minimum and maximum expectation values of $\bb w_\varphi$ with respect to the phase $\varphi$, we find from eq.~\eqref{eq:phase_optimisation} that 
\[ 
w_{\min/\max} =\frac12 P_{\rm single} \mp\left|\bra{\bar\xi}\rho_{\rm out,spin}\ket{\xi}\right|, 
\] 
and hence $w_{\min}+w_{\max}=P_{\rm single}$. 

Substituting this into eq.~\eqref{eq:single_spin_bound}, and using the fact that the concurrence lies in the interval $[0,1]$, we obtain 
\[ 
\max\{0,-2w_{\min}\} \leq C[\rho_{\rm out,spin}] \leq \min\{1,2w_{\max}\}. 
\]
We see then that, by varying the phase of a single witness construction, we can obtain both an upper and a lower bound on the concurrence without requiring full state reconstruction. In particular, the width of this interval is $2P_{\rm single}$, and so if $P_{\rm single} = 0$ (always true at tree-level) then a single measurement of the witness response recovers the same amount of information as the concurrence, as we have seen in several examples above.

The scattering amplitude determines an optimised witness whose response is negative whenever spin entanglement is generated at leading order. For gravity this statement applies to spin entanglement generated at order $G$. While a negative measured expectation value does certify entanglement independently of the dynamical model used to select the witness, the measurement alone does not identify the interaction responsible for the entanglement or the particle mediating it. In fact, different interactions can produce identical spin correlations, as illustrated by the common spin structure of our electromagnetic and gravitational results. Attributing an observed signal to a particular interaction or mediating particle therefore requires additional information about the dynamics and an understanding of the competing entangling channels.

In gravity, this distinction is especially important for the reasons discussed in the last section. If the initially separable particles interact only through local couplings to a gravitational mediator, then under the assumptions of Bose et al. and Marletto and Vedral a negative witness response certifies the quantum nature of the gravitational mediator \cite{Bose:2017nin,Marletto:2017kzi}. Our $S$-matrix formulation also makes contact with the complementary argument of Carney \cite{Carney:2021vvt}: assuming unitarity and Lorentz invariance, reproducing an entangling Newtonian two-body interaction requires massless bosonic degrees of freedom in the scattering Hilbert space, with a universal coupling to mass in the nonrelativistic limit. However, these assumptions do not uniquely select a spin-two mediator, since scalar exchange can also reproduce the Newtonian interaction \cite{Carney:2021vvt}. Identifying the mediator consequently requires information beyond the observation of entanglement, such as the detailed spin and kinematic dependence of the interaction. Our formalism supplies a calculable spin observable through which predictions for gravitationally generated entanglement can be tested. Its interpretation as evidence for particular gravitational degrees of freedom additionally depends on establishing the interaction responsible and the assumptions governing its mediation.

It is instructive to restore $\hbar$ in the leading gravitational response. The factor $G/b^2$ in $K_{\rm grav}$ becomes $\ell_{\rm P}^2/b^2$, where $\ell_{\rm P}^2=G\hbar/c^3$. For spin-$1/2$ particles at fixed masses, impact parameter and relative velocity, this contribution vanishes linearly with $\hbar$. At small relative speed $v$, within the hierarchy of eq.~\eqref{eq:em_packet_hierarchy}, we find $\min_\varphi\Delta w_{\parallel,\varphi}\simeq-\ell_{\rm P}^2c/(vb^2)$.

There are several interesting directions worth following up on. It would be interesting to compute the witness response to higher orders, where the spin-momentum entanglement becomes important, to understand what we can learn here. It would also be particularly interesting to understand how the inclusion of unobserved radiation and the associated infrared structure of the $S$-matrix affect the witness response, for example by generalising of our formalism to include amplitudes involving $2+m\to 2+n$ particles. We leave these interesting avenues of research to the future.

\newpage

\begin{acknowledgments}
We are grateful to Dogan Akpinar for discussions in earlier stages of this project, and we thank Chris White for useful comments on the draft. RA is funded by the Deutsche Forschungsgemeinschaft (DFG, German Research Foundation) under Germany’s Excellence Strategy – EXC 2121 ``Quantum Universe" – 390833306. NM is funded by the European Union (ERC, Classical+, 101200505). Views and opinions expressed are however those of the author(s) only and do not necessarily reflect those of the European Union or the European Research Council. Neither the European Union nor the granting authority can be held responsible for them. MRA is funded by the UK Science and Technology Facilities Council (STFC) PhD Studentship. For the purpose of open access, the authors have applied a Creative Commons Attribution (CC BY) licence to any Author Accepted Manuscript version arising from this submission.
AI tools were used to generate plots and to cross-check calculations. Scientific ideas, derivations, and results were developed and derived by the authors. N.M. is supported in part by complimentary software access provided through OpenAI’s ChatGPT for Academic Researchers program.
\end{acknowledgments}

\appendix

\section{Electromagnetic and gravitational spin amplitudes}

\label{sec:SpinAmplitudes}
We want to understand the witness response in both electromagnetic and gravitational scattering, and we will therefore need spin-dependent amplitudes for both interactions. We will construct the simplest tree amplitudes for elastic scattering $p_1,p_2\to p_1',p_2'$ of massive spin-$1/2$ fermions. Considering distinguishable fermions initially, for identical fermions we will order the outgoing momentum channels to label the two measured spins and include the exchange contribution with the relative fermionic minus sign.

We choose the spin quantisation axis to be along $z$, which we define in the preparation-frame, and obtain the external spinors by applying rotation-free boosts to the rest-frame spin states. We write $q=p_1'-p_1=p_2-p_2'$ and $t=q^2$, with the infrared prescription of section~\ref{sec:ExactPackets} understood in the propagator denominators when needed.

The current on each line is a $2\times2$ spin matrix, with $a_i$ and $a_i'$ labelling the incoming and outgoing spins. We use $(J_i^\mu)^{a_i^\prime}{}_{a_i}=\bar u^{a_i^\prime}(p_i^\prime)\gamma^\mu u_{a_i}(p_i)$ with $\bar u_{a_i^\prime}(p_i)u_{a_i}(p_i)=2m_i\delta_{a_i^\prime a_i}$. Products of current components on different lines give the two-particle matrix elements, with outgoing indices $a_1',a_2'$ and incoming indices $a_1,a_2$ as in eq.~\eqref{eq:amp_b}. We use $i$ and $i'$ as spinor labels for $p_i$ and $p_i'$, so the scalar pairings are $\langle i'i\rangle^{a_i'}{}_{a_i}\coloneqq\langle p_i'^{a_i'}|p_i^{a_i}\rangle$ and  $[i'i]^{a_i'}{}_{a_i}\coloneqq[p_i^{'a_i'}|p_i^{a_i}]$. For a more detailed discussion, see~\cite{Caban:2013ofa}.

For electric charges $e_1$ and $e_2$, contracting the two currents with the photon propagator gives the direct electromagnetic amplitude
\[\label{eq:electromagnetic_spin_amplitude}
\bigl(\M_t^{\rm em}\bigr)^{a_1'a_2'}{}_{a_1a_2}=\frac{e_1e_2}{t}\,(J_1^\mu)^{a_1'}{}_{a_1}(J_{2\mu})^{a_2'}{}_{a_2}.
\]
The spin dependence is entirely contained in the currents, which keep their full momentum-transfer dependence before the packet integration is performed.
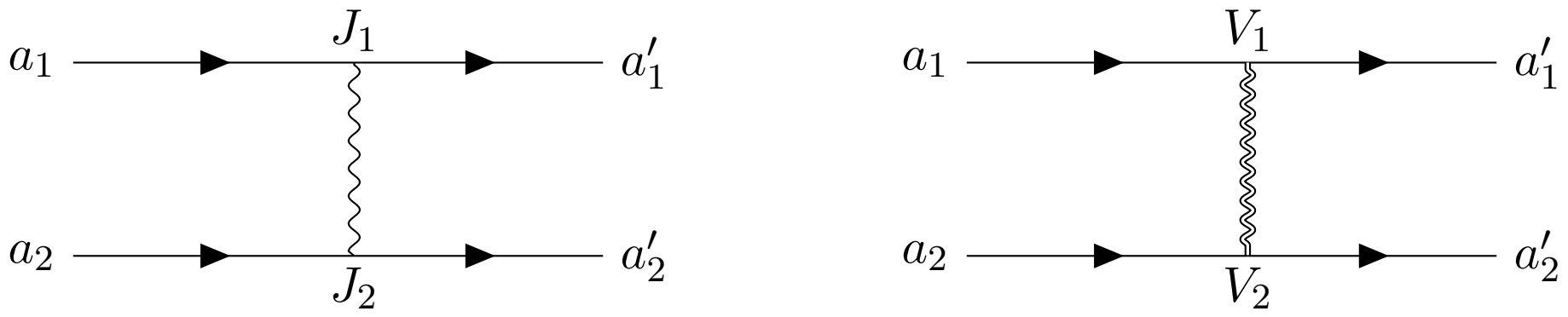
\begin{figure}[!htb]
    \centering
    \begin{subfigure}{.45\textwidth}
    \tikzfeynmanset{
    every blob={/tikz/fill=blue!10,/tikz/inner sep=2pt,/tikz/minimum size=0.5cm},
    every dot={/tikz/fill=red!30,/tikz/inner sep=2pt}}
    \begin{tikzpicture}
    \begin{feynman}
        \vertex at (1.5,0) (a1) {$a_1$};
        \vertex at (4,0) (a1m);
        \vertex at (6.25,0) (a1p) {$a_1'$};
        \vertex at (4.0,0.0) (e);
        \vertex at (4.0,-1.5) (g);
        \vertex at (1.5,-1.5) (a2) {$a_2$};
        \vertex at (4,-1.5) (a2m);
        \vertex at (6.25,-1.5) (a2p) {$a_2'$};
        \diagram*{
            (a1) -- [fermion] (a1m),
            (a1m) -- [fermion] (a1p),
            (e) -- [photon] (g),
            (a2) -- [fermion] (a2m),
            (a2m) -- [fermion] (a2p)
        };
        \node at (4.0,0.25) (e1) {$J_1$};    
        \node at (4.0,-1.75) (f1) {$J_2$};   
    \end{feynman}%
    \end{tikzpicture}
    \end{subfigure}
    \begin{subfigure}{.45\textwidth}
    \tikzfeynmanset{
    every blob={/tikz/fill=blue!10,/tikz/inner sep=2pt,/tikz/minimum size=0.5cm},
    every dot={/tikz/fill=red!30,/tikz/inner sep=2pt}}
    \begin{tikzpicture}
    \begin{feynman}
        \vertex at (1.5,0) (a1) {$a_1$};
        \vertex at (4,0) (a1m);
        \vertex at (6.25,0) (a1p) {$a_1'$};
        \vertex at (4.0,0.0) (e);
        \vertex at (4.0,-1.5) (g);
        \vertex at (1.5,-1.5) (a2) {$a_2$};
        \vertex at (4,-1.5) (a2m);
        \vertex at (6.25,-1.5) (a2p) {$a_2'$};
        \diagram*{
            (a1) -- [fermion] (a1m),
            (a1m) -- [fermion] (a1p),
            (e) -- [graviton] (g),
            (a2) -- [fermion] (a2m),
            (a2m) -- [fermion] (a2p)
        };
        \node at (4.0,0.25) (e1) {$V_1$};    
        \node at (4.0,-1.75) (f1) {$V_2$};   
    \end{feynman}%
    \end{tikzpicture}
    \end{subfigure}
    \caption{Relevant $t$-channel diagrams for QED and the gravitational scattering}
\end{figure}

For gravity, we expand $g_{\mu\nu}=\eta_{\mu\nu}+\kappa h_{\mu\nu}$, with $\kappa^2=32\pi G$. Between on-shell external spinors, the fermion--graviton vertex is given by~\cite{Holstein:2008sx}
\[
(V_i^{\mu\nu})^{a_i'}{}_{a_i}=-\frac{i\kappa}{8}\left[(J_i^\mu)^{a_i'}{}_{a_i}P_i^\nu+(J_i^\nu)^{a_i'}{}_{a_i}P_i^\mu\right],\qquad P_i=p_i+p_i'.
\]
We use the massless de Donder propagator $i\Pi_{\mu\nu,\rho\sigma}/t$, whose numerator is
\[
\Pi_{\mu\nu,\rho\sigma}=\frac12\left(\eta_{\mu\rho}\eta_{\nu\sigma}+\eta_{\mu\sigma}\eta_{\nu\rho}-\eta_{\mu\nu}\eta_{\rho\sigma}\right).
\]
With our choice of spinor phases, the sum of the angle and square brackets on line $i$ is $\bar u^{a_i^\prime}(p_i^\prime) u_{a_i}(p_i)$. Using the on-shell scalar identity
\[
P_{i\mu}(J_i^\mu)^{a_i'}{}_{a_i}=2m_i\left(\langle i'i\rangle^{a_i'}{}_{a_i}+[i'i]^{a_i'}{}_{a_i}\right),
\]
the amplitude is then
\[\label{eq:gravitational_spin_amplitude}
\bigl(\M_t^{\rm grav}\bigr)^{a_1'a_2'}{}_{a_1a_2}&=-\frac{\kappa^2}{32t}\Bigl[(P_1\cdot P_2)(J_1^\mu)^{a_1'}{}_{a_1}(J_{2\mu})^{a_2'}{}_{a_2}+P_{2\mu}P_{1\nu}(J_1^\mu)^{a_1'}{}_{a_1}(J_2^\nu)^{a_2'}{}_{a_2}\\
&\hspace{3em}-4m_1m_2\left(\langle1'1\rangle^{a_1'}{}_{a_1}+[1'1]^{a_1'}{}_{a_1}\right)\left(\langle2'2\rangle^{a_2'}{}_{a_2}+[2'2]^{a_2'}{}_{a_2}\right)\Bigr].
\]
The on-shell conditions and the massive spinor relations also give
\[
q\cdot P_i=0,\qquad q_\mu(J_i^\mu)^{a_i'}{}_{a_i}=0,\qquad q_\mu(V_i^{\mu\nu})^{a_i'}{}_{a_i}=0.
\]
These are the Ward identities on the two fermion lines, which remove longitudinal gauge contributions to the photon and graviton exchange amplitudes. 

For identical fermions, the exchange diagram connects $p_1$ to $p_2'$ and $p_2$ to $p_1'$, with $u=(p_2'-p_1)^2$. We obtain $(\M_u)^{a_1'a_2'}{}_{a_1a_2}$ from the direct amplitude by exchanging $(p_1',a_1')\leftrightarrow(p_2',a_2')$, keeping the incoming momentum--spin pairs fixed, so the full amplitude is
\[
(\M_{\rm id})^{a_1'a_2'}{}_{a_1a_2}=(\M_t)^{a_1'a_2'}{}_{a_1a_2}-(\M_u)^{a_1'a_2'}{}_{a_1a_2}.
\]
For the distinguishable-particle witness calculation, we insert the direct amplitude into eq.~\eqref{eq:amp_b} to obtain the Pauli coefficients of eq.~\eqref{eq:Fano_Amp}. The momentum-space amplitudes also enter the final-state construction, with $\M_{\rm id}$ giving the identical-fermion matrix elements in the specified outgoing order. As a check on the gravitational sign and normalisation, the leading spin-independent term (monopole) in the nonrelativistic limit, with $t\simeq-|{\bm q}|^2$, gives
\[
\bigl(\M_t^{\rm grav}\bigr)^{a_1'a_2'}{}_{a_1a_2}&\simeq\frac{16\pi Gm_1^2m_2^2}{|{\bm q}|^2}\,\delta_{a_1'a_1}\delta_{a_2'a_2},\\
\widetilde V({\bm q})^{a_1'a_2'}{}_{a_1a_2}&=-\frac{\bigl(\M_t^{\rm grav}\bigr)^{a_1'a_2'}{}_{a_1a_2}}{4m_1m_2}\simeq-\frac{4\pi Gm_1m_2}{|{\bm q}|^2}\,\delta_{a_1'a_1}\delta_{a_2'a_2}.
\]
We recover the spin-independent attractive Newtonian potential $V(r)=-Gm_1m_2/r$ after a Fourier transform.

\section{Impact-parameter integrations}
\label{app:ImpactIntegrals}

In the leading narrow-packet approximation of section~\ref{sec:EMWitness},
the forward on-shell constraints $\delta(2E_1q^0-2pq_z)\delta(2E_2q^0+2pq_z)$ supply the factor $1/[4p(E_1+E_2)]=1/(4p\sqrt{s})$, while the
two Gaussian packet overlaps give $e^{-q^2/(4\sigma^2)}$. Thus
\[\label{eq:em_forward_packet_fold}
\A^{\rm em}_{\rm ss}(b)\simeq
\frac{1}{4p\sqrt{s}}\int\frac{\dd^2\bm q}{(2\pi)^2}\,
e^{i\bm b\cdot\bm q}e^{-q^2/(4\sigma^2)}
\M^{\rm em}_{\rm ss}(\bm q).
\]
Writing $\bm q=q(\cos\theta,\sin\theta,0)$ and
$\bm b=b(\cos\phi_b,\sin\phi_b,0)$, the angular integrals are
\begin{align*}
\int_0^{2\pi}\dd\theta\,e^{ibq\cos(\theta-\phi_b)}
&=2\pi J_0(bq),\\
\int_0^{2\pi}\dd\theta\,e^{ibq\cos(\theta-\phi_b)}
\binom{\cos(2\theta)}{\sin(2\theta)}
&=-2\pi J_2(bq)\binom{\cos(2\phi_b)}{\sin(2\phi_b)}.
\end{align*}

Define $I_n(b)=\int_0^\infty q\,\dd q\,
e^{-q^2/(4\sigma^2)}J_n(bq)$ for $n=0,2$.
The two-dimensional Gaussian transform gives
\[
I_0(b)=\frac{1}{2\pi}\int_{\mathbb R^2}\dd^2\bm q\,
e^{-q^2/(4\sigma^2)+i\bm b\cdot\bm q}
=2\sigma^2e^{-b^2\sigma^2}.
\]
For $b>0$, using $\dd J_0(bq)/\dd q=-bJ_1(bq)$ and integrating
by parts, with $J_0(0)=1$, yields
\[
\int_0^\infty\dd q\,e^{-q^2/(4\sigma^2)}J_1(bq)
=\frac{1}{b}-\frac{I_0(b)}{2b\sigma^2}
=\frac{1-e^{-b^2\sigma^2}}{b}.
\]
The recurrence $J_2(z)=2J_1(z)/z-J_0(z)$ then gives
\begin{equation}
\label{eq:em_bessel_integral}
I_2(b)=\frac{2(1-e^{-b^2\sigma^2})}{b^2}-I_0(b)
=\frac{2}{b^2}\left[1-(1+b^2\sigma^2)e^{-b^2\sigma^2}\right].
\end{equation}
This expression is regular at $b=0$, with
$I_2(b)=b^2\sigma^4+\mathcal O(b^4\sigma^6)$.
For separated packets, $b\sigma\gg1$, the isotropic contribution
$I_0(b)$ is exponentially suppressed and $I_2(b)\simeq2/b^2$.
The minus sign in the quadrupole angular integral cancels that in
eq.~\eqref{eq:em_leading_spin_tensor}, giving the quadrupole coefficient
$K_{\rm em}=e^2/[4\pi p(\sqrt{s}+m_1+m_2)b^2]$ and the angular dependence of
eq.~\eqref{eq:em_separated_spin}.

\newpage
\bibliography{EntanglementAmps.bib}
\bibliographystyle{JHEP}
\newpage

\end{document}